%% file: main.tex
\documentclass[11pt]{article}

\usepackage[letterpaper,margin=1in]{geometry}
\usepackage{natbib}

\input{math_commands.tex}

\usepackage{url}
\usepackage{booktabs} 
\usepackage{graphicx}
\usepackage{multirow}
\usepackage{xcolor}
\usepackage{enumitem}
\usepackage{makecell}
\usepackage{colortbl}
\definecolor{rowshade}{HTML}{E8F1F8}
\usepackage{tabularx}
\usepackage{amssymb} 
\usepackage{tikz}
\usetikzlibrary{positioning,fit}
\usepackage{hyperref}
\hypersetup{
    colorlinks=true,
    allcolors=blue!50!black,
    pdftitle={Retrieval Strategies Matter: A Systematic Evaluation of LLM-Based Customs Tariff Classification},
    pdfauthor={Wei Ming Neo; Harsh Rao Dhanyamraju; Wei Guang Lee; Jasmine Quek Xiao Hui; Gangzhe Chen; Wang Mo; Aaron Lee},
    pdfsubject={LLM-based customs tariff classification and retrieval strategies}
}

\title{Retrieval Strategies Matter: A Systematic Evaluation of LLM-Based Customs Tariff Classification}

\author{
Wei Ming Neo\textsuperscript{1}\thanks{Work performed while employed as a Data Scientist at SAP SE.}
\qquad
Harsh Rao Dhanyamraju\textsuperscript{2}
\qquad
Wei Guang Lee\textsuperscript{2}\\[0.7em]
Jasmine Quek Xiao Hui\textsuperscript{2}
\qquad
Gangzhe Chen\textsuperscript{2}
\qquad
Wang Mo\textsuperscript{2}\\[0.7em]
Aaron Lee\textsuperscript{2}\\[1em]
\textsuperscript{1}\,Nanyang Technological University, Singapore
\qquad
\textsuperscript{2}\,SAP SE
}
\date{}
\begin{document}

\maketitle

\begin{abstract}
Large language models offer a promising approach to customs tariff classification, but reliable fine-grained classification requires access to large and evolving tariff nomenclatures. While retrieval can provide this information at inference time, it remains unclear how retrieval strategy affects classification performance relative to the capability of the underlying model. We systematically evaluate four retrieval strategies across eight LLMs and 900 classification tasks spanning the 10-digit HTSUS and EU TARIC nomenclatures. We find that retrieval strategy is a major determinant of performance: effective retrieval narrows gaps between model tiers, and weaker models with appropriate retrieval can outperform stronger models with less effective retrieval. Hierarchical guidance particularly benefits weaker models, whereas stronger models perform comparably with simpler, more efficient heading-level retrieval. Retrieval from the applicable nomenclature also substantially reduces invalid-code generation compared with parametric inference and open-web search. As an exploratory extension, augmenting hierarchical retrieval with web search provides complementary classification information but can reduce nomenclature adherence for some models. Overall, tariff classification performance depends not only on model capability, but critically on how tariff information is retrieved and presented.

\end{abstract}

\section{Introduction}

Every internationally traded good must be assigned a commodity code under a standardised tariff nomenclature, such as the Harmonized System (HS), the U.S. Harmonized Tariff Schedule (HTSUS), or the EU Integrated Tariff (TARIC). This code determines applicable duties, regulatory requirements, and other trade compliance obligations, and errors can result in incorrect duty payments, shipment delays, and financial penalties. Yet determining the correct code is far from straightforward. Classification experts must navigate large, hierarchical nomenclatures containing thousands of code positions while interpreting binding legal notes and classification rules. At the scale of hundreds of millions of customs declarations processed annually across major trading economies, this expert-driven process is both time-consuming and difficult to scale.

Large Language Models (LLMs) offer a promising path toward automating parts of the tariff classification process. Their ability to interpret product descriptions and reason over tariff provisions and classification rules makes them well suited to supporting this traditionally expert-driven task. However, given the high stakes of misclassification, LLMs are better positioned as human-in-the-loop decision-support tools, providing ranked candidate codes for expert review rather than making final classification decisions. To provide reliable recommendations in this role, LLMs must be grounded in the applicable tariff nomenclature, as their parametric knowledge may be incomplete or outdated. Retrieval-Augmented Generation (RAG) therefore provides a natural approach for grounding model recommendations in relevant tariff information retrieved at inference time.



However, \textit{how} retrieval should be incorporated into LLM-based tariff classification remains unclear. A system may retrieve commodity codes directly, first identify relevant headings to narrow the search space, progressively traverse the tariff hierarchy from broader categories to more specific codes, or seek external evidence through web search. These strategies differ in the information presented and how they constrain the search space, potentially affecting both accuracy and efficiency. At the same time, improvements in LLM capability may reduce the extent to which retrieval design influences performance. This raises a central practical question: how much does retrieval strategy matter relative to model choice?  

To address this question, we systematically investigate how retrieval strategy and model capability jointly shape LLM-based tariff classification. Our main contributions include: 

\noindent\textbf{(1)} We compare four retrieval strategies across eight LLMs and 900 classification tasks spanning HTSUS and TARIC, systematically evaluating the impact of retrieval design on classification performance. 

\noindent\textbf{(2)} We show that the value of retrieval structure is model-dependent: hierarchical guidance substantially benefits models that struggle with broader candidate sets, but adds little for models that already resolve them effectively. 

\noindent\textbf{(3)} We evaluate retrieval beyond accuracy through nomenclature adherence, latency, token usage, and cost, revealing practical trade-offs between retrieval structure, reliability, and efficiency.

\noindent\textbf{(4)} We explore a fifth strategy combining hierarchical retrieval with web search to assess whether external evidence provides complementary classification information and how it affects nomenclature adherence.


\section{Background and Related Work}
\subsection{Automated Tariff Classification}
Tariff nomenclatures organize products hierarchically, with increasingly specific classifications at successive levels. Under the HS, goods are organized into 2-digit chapters, 4-digit headings, and 6-digit subheadings. National and regional nomenclatures further extend these subheadings to more granular tariff positions; for example, the HTSUS and TARIC contain codes extending to 10 digits. Throughout this work, we refer to these final 10-digit positions as endlines. Classification therefore requires progressively narrowing a product from a broad product category to a specific endline, while accounting for the descriptions, legal notes, and classification rules governing each level.

Automated tariff classification has traditionally been approached as supervised classification, learning mappings from product information to tariff codes \citep{ding2015auto, altaheri2019exploring, lee2021classification, anggoro2025harmonized}. Beyond text-only methods, several studies have explored multimodal classification by combining textual and visual product information \citep{7300958,li2019customs,amel2024multimodal}. Recent work finds that supervised classifiers perform well in-distribution but generalize poorly across datasets, whereas general-purpose LLMs are more robust across domains \citep{marra2026automatic}. Building on this potential, subsequent work explored LLM-based approaches to tariff classification. ATLAS \citep{yuvraj2025atlas}, for example, benchmarks LLMs on 10-digit HTSUS classification and shows that domain-specific supervised fine-tuning substantially improves over zero-shot inference, highlighting the limitations of relying on general-purpose parametric knowledge alone. 

\subsection{Retrieval and Structured Reasoning for Tariff Classification}
These limitations in turn motivated retrieval-augmented generation (RAG) approaches, which ground language models with external information retrieved at inference time \citep{lewis2020retrieval}. Applying this to tariff classification, \citet{lee2024explainable} retrieve evidence from tariff manuals and previous expert rulings to support classification and interpretability.

Other work incorporates external information through more structured search and reasoning processes. \citet{yang2025hscodecomp} introduce HSCodeComp, a benchmark that frames tariff classification as hierarchical rule application and deep search, requiring models to navigate the nomenclature and consult relevant legal notes. Using HSCodeComp, \citet{zhang2026deterministic} propose a deterministic agentic workflow that structures product and rule reasoning into successive retrieval-grounded stages. Complementing these efforts, \citet{judy2024benchmarking} benchmark commercial HTSUS classification systems and find substantial variation in their accuracy and transparency. 

Collectively, these studies demonstrate the value of retrieval and structured reasoning for tariff classification. However, prior work has largely evaluated individual retrieval mechanisms in isolation, leaving it unclear how different retrieval strategies compare under a common evaluation setting and how their effectiveness varies with model capability.

\section{Task Formulation and Retrieval Strategies}
\subsection{Task Formulation}
Let $\mathcal{C}$ denote the set of valid tariff codes in the applicable nomenclature. Given a product $x$ with ground-truth code $c^* \in \mathcal{C}$, we formulate tariff classification as a human-in-the-loop recommendation task in which the model returns a ranked list of candidate codes for expert review. Given an LLM $m$ and retrieval strategy $r$, the classification procedure $F$ produces
\begin{equation}
F(x; m, r) = [c_1, c_2, \ldots, c_k],
\qquad c_i \in \mathcal{C},
\end{equation}
where $c_1$ is the top-ranked recommendation.

Rather than relying solely on the original product description, we augment each product using $V$ complementary views:
\begin{equation}
x = [x_{\mathrm{desc}}; x^{(1)}; \ldots; x^{(V)}],
\end{equation}
where $x_{\mathrm{desc}}$ is the original description, $x^{(v)}$ is the $v$-th product view, and \texttt{[;]} denotes concatenation.

For a dataset of $N$ products, we evaluate the resulting recommendations using top-$k$ accuracy:
\begin{equation}
\mathrm{Acc@}k_d =
\frac{1}{N}\sum\nolimits_{i=1}^{N}
\mathbb{I}\left[c_{i,d}^* \in F_{k,d}(x_i;m,r)\right],
\quad
d\in\{4,6,10\},
\end{equation}
where $c_{i,d}^*$ and $F_{k,d}$ denote the $d$-digit prefixes of the ground-truth code and top-$k$ recommendations, respectively, and $\mathbb{I}[\cdot]$ is the indicator function. At $d=10$, this reduces to exact endline matching.

\subsection{Retrieval Strategies}
We evaluate four end-to-end retrieval strategies that vary in the source and structure of information available to the model during classification. In addition, we include a parametric baseline without external retrieval to quantify the benefit of retrieval augmentation. We focus our analysis on nomenclature-based retrieval as preliminary experiments on our evaluation data did not reveal a measurable benefit from incorporating legal notes (Appendix \ref{appendix:legal-notes-ablation}).

\paragraph{Parametric.}
The model receives only the product input and predicts tariff codes from its parametric knowledge, without external retrieval.

\paragraph{Web Search.}
The model is equipped with a web search tool and iteratively retrieves classification-relevant information from external web sources. This may include tariff provisions, headings, subheadings, endlines, and related classification evidence. 

The remaining three strategies operate over a curated corpus derived from the applicable tariff nomenclature, differing in how they exploit its hierarchical structure:

\paragraph{Endline RAG.} We organize the tariff nomenclature into endline-level chunks, each containing an individual endline with its chapter, heading, and subheading context. Relevant chunks are retrieved from across the nomenclature for each product view and provided to the model for final selection.

\paragraph{Heading RAG.} We organize the tariff nomenclature into heading-level chunks, each containing all endlines under a given heading, and retrieve relevant chunks for each product view. This narrows retrieval to groups of heading-related endlines. The resulting endlines, together with their heading and subheading context, are then presented to the model all at once, without progressive narrowing.

\paragraph{Guided RAG.} Candidate headings are first identified from the nomenclature, after which the model is guided through the tariff hierarchy in successive stages: heading $\rightarrow$ subheading $\rightarrow$ endline. At each stage, multiple candidates may be retained, and their child codes and descriptions are pooled for the next-stage selection. This mirrors the hierarchical process of human tariff classification, where classifiers progressively navigate the nomenclature from broader categories to increasingly specific tariff codes.

An illustrative example of the nomenclature context provided to the LLM under Endline RAG, Heading RAG, and Guided RAG is provided in Appendix~\ref{appendix:retrieval-strategy-illustrations}.

\section{Experimental Setup}
\subsection{Dataset}

We evaluate on 900 product classification tasks drawn from three sources: HSCodeComp \citep{yang2025hscodecomp}, an e-commerce HTSUS classification dataset from Alibaba; the European Binding Tariff Information (EBTI) repository, which contains binding tariff rulings issued by EU customs authorities; and the U.S. Customs and Border Protection (CBP) CROSS repository, which contains published U.S. customs rulings. We sample 300 tasks from each source to form the combined evaluation set spanning e-commerce products, EU tariff rulings under TARIC, and U.S. customs rulings under HTSUS. For each product, we use GPT-5.5 to generate three structured views (intrinsic, material, and functional) of the product description which are fixed across all experiments and serve as enriched query representations for retrieval. Details on dataset collection, preprocessing, and statistics are provided in Appendix~\ref{appendix:dataset}.

\subsection{Models}
We evaluate eight LLMs from four providers, pairing lower- and higher-capability models to examine how retrieval interacts with model capability: GPT-5.5 and GPT-5.4 Nano (OpenAI), Claude Sonnet 4.6 and Haiku 4.5 (Anthropic), Gemini 3.5 Flash and 3.1 Flash Lite (Google), and Mistral Medium 3.5 and Small 4 (Mistral AI). Models are accessed through LiteLLM using provider-default inference settings and produce structured outputs comprising reasoning and a ranked list of endline recommendations. Prompts and retrieval configurations are held constant across models.

\subsection{Retrieval Configuration}
All vector-based retrieval uses \texttt{text-embedding-3-large} embeddings, with queries issued separately for each of the three product views and candidates deduplicated by code. We retrieve 100 endline candidates per view for Endline RAG and 20 heading candidates per view for Heading RAG and Guided RAG.

For heading retrieval, we use the union of vector-retrieved candidates and candidates proposed by the LLM under evaluation, which provides the strongest candidate recall among the configurations evaluated in our preliminary experiments. We use this configuration for both Heading RAG and Guided RAG to provide a stronger heading retrieval baseline for systematic evaluation.

Appendix ~\ref{appendix:candidate_retrieval_method_ablation} details our preliminary experiments comparing alternative candidate retrieval methods and retrieval depths, which motivate the configurations adopted.

For Web Search, we use Perplexity Sonar as the search backend within a ReAct-style agentic loop. We provide a budget of up to 10 Sonar API calls, allowing the LLM to iteratively retrieve additional information as needed. As a single Sonar call typically involves multiple underlying web searches, this budget permits substantial interaction with external web evidence.

\subsection{Evaluation Metrics}
For each task, models are prompted to return a ranked list of 10 endline recommendations. We evaluate top-$k$ classification accuracy at the 4-digit, 6-digit, and 10-digit levels, reporting top-1 and top-5 results in the main analysis. A prediction is correct at a given level if the corresponding prefix of any of the top-$k$ recommendations matches the ground-truth tariff code. We also report the invalid-code task rate, defined as the fraction of tasks containing at least one invalid code among the 10 recommendations, as a measure of nomenclature adherence. To assess computational efficiency, we report median latency, token usage, and estimated cost per classification task.

\section{Results}
\label{results} 
Table~\ref{tab:results_avg} presents the main results across models and retrieval strategies, averaged over the three data sources. Per-source results are provided in Appendix~\ref{appendix:results_by_source}. A clear pattern emerges: while model capability remains important, performance varies substantially with how models access and navigate the tariff nomenclature. We examine this interaction in detail below, together with its implications for classification depth, nomenclature adherence, and computational efficiency.

\vspace{-2mm}
\input{tables/main_table}

\subsection{Overall Performance Across Retrieval Strategies}
Parametric inference is the weakest strategy overall. Without access to the applicable tariff nomenclature, most models struggle particularly at the 10-digit endline level. Mistral Small 4 and Claude 4.5 Haiku, for example, achieve only $3.8\%$ top-5 endline accuracy. The two large reasoning models, Gemini 3.5 Flash and GPT 5.5, perform considerably better, reaching $31.4\%$ and $36.9\%$ top-1 endline accuracy and exceeding $55\%$ top-5 accuracy. Their stronger parametric performance may be partly attributable to more extensive reasoning, as reflected by their substantially higher output-token usage. Nevertheless, their parametric results remain well below the performance achieved when retrieval is incorporated.

Web Search improves substantially over parametric inference for all models, indicating that open-web retrieval provides useful information beyond what is available from model parameters alone. However, the magnitude of these gains varies considerably across models. Notably, the Mistral models, despite outperforming GPT 5.4 Nano under other retrieval strategies, perform worse under Web Search. This suggests that access to external information alone is insufficient: performance also depends on the model's ability to formulate useful searches, identify relevant evidence, and incorporate it into its classification decision. This is particularly notable given that the evaluation tasks originate from publicly accessible sources and may themselves be discoverable through web search, as illustrated by representative retrieval examples in Appendix~\ref{appendix:data_leakage}. Nevertheless, potential access does not guarantee retrieval of the relevant evaluation records and therefore does not necessarily translate into an accuracy gain.

The nomenclature-grounded strategies---Endline RAG, Heading RAG, and Guided RAG---produce the strongest and most consistent endline performance across model families. The magnitude and consistency of these improvements indicate that access to the relevant nomenclature, rather than parametric knowledge alone, is a key determinant of fine-grained tariff classification performance. Nonetheless, these strategies depend on retrieval recall, as the relevant nomenclature must be retrieved for correct classification.

\subsection{Performance Across Hierarchy Levels}

\begin{figure}[t]
    \centering
    \vspace{-3mm}
    \includegraphics[
        alt={Heat map with eight language models as rows and five retrieval strategies as columns. Each cell is the percentage-point drop in top-5 accuracy from 4-digit headings to 10-digit endlines. Parametric and web-only methods generally have larger drops than nomenclature-grounded Endline, Heading, and Guided RAG; the largest drop is 63.8 points for Mistral Medium 3.5 with parametric inference, and the smallest is 3.7 points for GPT-5.5 with Heading RAG.},
        width=0.7\linewidth,
        height=0.23\textheight,
        keepaspectratio
    ]{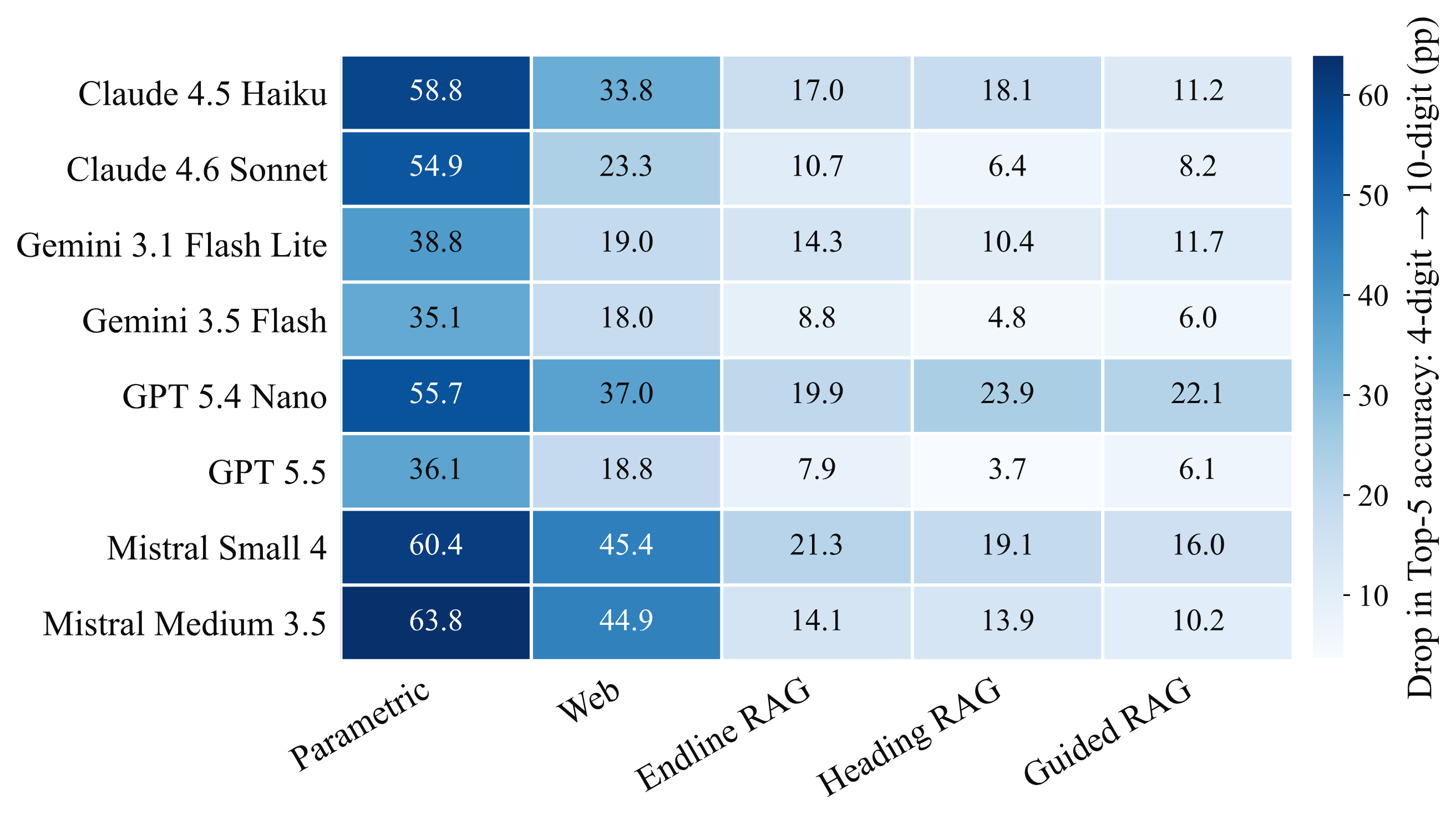}
    \vspace{-3mm}
    \caption{Heat map of the reduction in top-5 accuracy from the 4-digit heading to the 10-digit endline level across models and retrieval strategies, measured in percentage points (pp).}
    \vspace{-4mm}
    \label{fig:top5_accuracy_drop_heatmap}
\end{figure}

The importance of retrieval becomes particularly apparent as classification moves deeper into the tariff hierarchy. Figure~\ref{fig:top5_accuracy_drop_heatmap} shows the reduction in top-5 accuracy between the 4-digit heading and 10-digit endline levels in percentage points (pp). Under parametric inference, every model experiences substantial degradation, with losses ranging from $35.1$--$63.8$~pp. For the Mistral models, the decline exceeds $60$~pp. These results indicate that identifying a broadly relevant heading from parametric knowledge is considerably easier than distinguishing the correct endline. 

Web Search partially mitigates this degradation, reducing the heading-to-endline loss to $18.0$--$45.4$~pp. However, the gap remains substantially larger than under retrieval from the applicable nomenclature. Under Endline RAG, the loss falls to $7.9$--$21.3$~pp, while Heading RAG and Guided RAG reduce it further for many models. Thus, grounding the model in the applicable nomenclature provides increasing value as the required classification becomes more fine-grained.

The extent to which retrieval mitigates the heading-to-endline accuracy drop also depends on model capability. Under Heading RAG, GPT 5.5, Gemini 3.5 Flash, and Claude 4.6 Sonnet lose only $3.7$~pp, $4.8$~pp, and $6.4$~pp, respectively, between heading and endline top-5 accuracy. In contrast, GPT 5.4 Nano, Mistral Small 4, and Claude 4.5 Haiku lose $23.9$~pp, $19.1$~pp, and $18.1$~pp. Guided RAG reduces these losses for the weaker models to $22.1$~pp, $16.0$~pp, and $11.2$~pp, respectively. This interaction suggests that retrieval alone does not eliminate the difficulty of fine-grained classification: model capability also determines how effectively a retrieved candidate space can be resolved.

\subsection{Retrieval Strategy vs.\ Model Capability}

While model capability remains important, retrieval can substantially narrow the performance gap between models of different capability tiers. Under parametric inference, Claude 4.5 Haiku achieves $3.8\%$ top-5 endline accuracy, compared with $26.9\%$ for Claude 4.6 Sonnet---a gap of $23.1$~pp. Under Guided RAG, the corresponding accuracies increase to $70.9\%$ and $82.9\%$, reducing the gap to $12.0$~pp. Similar compression is observed with other retrieval strategies and model families. Thus, although model capability remains important, its relative effect becomes less pronounced when models are augmented with relevant external information.


The advantage of retrieval becomes clearer when compared with model upgrades: across model families, augmenting a weaker model with retrieval yields substantially larger gains than upgrading to a stronger model under parametric inference. For example, Guided RAG improves Claude Haiku by $41.6$ pp in top-1 endline accuracy, compared with $13.3$ pp from upgrading Haiku to Sonnet under parametric inference; the same pattern holds for Mistral and Gemini.

More strikingly, the choice of retrieval strategy can outweigh substantial differences in model capability. With Guided RAG, Gemini 3.1 Flash Lite achieves $75.9\%$ top-5 endline accuracy, outperforming higher-capability models such as GPT-5.5, Claude 4.6 Sonnet, and Gemini 3.5 Flash when they rely on less effective retrieval strategies. For example, GPT-5.5 reaches only $74.9\%$ with Web Search and $71.4\%$ with Endline RAG. Thus, a lightweight model paired with effective retrieval can outperform substantially more capable models paired with less effective retrieval. 

These results identify retrieval strategy as a particularly strong performance lever for tariff classification: increasing model capability improves performance, but providing models with appropriate external information, particularly retrieval grounded in the applicable tariff nomenclature, can yield substantially larger gains.

\subsection{Retrieval Structure and Model Capability}
\label{results:retrieval_structure_and_model_capability}
Beyond whether retrieval is provided, its structure also affects how effectively models can use the retrieved information. Heading RAG exposes the model to a larger heading-scoped candidate set, whereas Guided RAG progressively narrows this space through hierarchical traversal.

This distinction is particularly important for weaker models. GPT 5.4 Nano achieves $20.1\%$ top-1 and $40.2\%$ top-5 endline accuracy under Heading RAG, compared with $27.6\%$ and $54.2\%$ under Guided RAG. Mistral Small 4 similarly improves from $29.2\%$ to $36.8\%$ top-1 and from $48.7\%$ to $58.6\%$ top-5, while Claude 4.5 Haiku improves from $39.2\%$ to $43.2\%$ top-1 and from $60.6\%$ to $70.9\%$ top-5. These consistent gains suggest that progressive narrowing provides useful decision scaffolding for models that struggle with the larger candidate sets exposed by Heading RAG.

Interestingly, the advantage of explicit hierarchical guidance largely disappears for stronger reasoning models. Top-5 endline accuracy is nearly identical under Heading RAG and Guided RAG for Gemini 3.5 Flash ($87.9\%$ and $88.3\%$) and Claude 4.6 Sonnet ($82.6\%$ and $82.9\%$), respectively, while GPT 5.5 performs slightly better under Heading RAG ($88.7\%$ vs.\ $87.6\%$). Moreover, these models exhibit smaller heading-to-endline degradation under Heading RAG than Guided RAG (Figure~\ref{fig:top5_accuracy_drop_heatmap}). This suggests that sufficiently capable reasoning models can navigate a large heading-scoped candidate set with high precision without requiring explicit traversal through each level of the hierarchy. Paired McNemar tests further support this model-dependent effect (Appendix \ref{appendix:significance_tests}). 

This interaction also creates a practical cost--accuracy trade-off. Although Heading RAG and Guided RAG use the same initial candidate-heading retrieval configuration, they process the resulting search space differently. Heading RAG retrieves candidates in bulk and requires relatively large input contexts ($22$k--$32$k tokens), but generates fewer output tokens. Guided RAG progressively filters the retrieved context to about $10$k input tokens per query, but requires substantially more output generation during its iterative traversal. As shown in the cost analysis in Appendix~\ref{appendix:cost_analysis}, the higher output-token usage can make Guided RAG more costly despite its smaller input context, since output tokens are typically priced more heavily than input tokens. The iterative nature of Guided RAG also makes it slower than Heading RAG for the larger reasoning models, with Heading RAG achieving as much as $48\%$ lower latency in the case of Claude 4.6 Sonnet. For stronger models, Heading RAG may therefore offer a better efficiency–accuracy trade-off, whereas weaker models may benefit from the additional structure of Guided RAG. More broadly, these findings shed new light on the role of human-inspired reasoning structures in LLM-based tariff classification: replicating the step-by-step hierarchical process used by human classifiers is not necessarily required for strong performance. 

\subsection{Nomenclature Adherence and Practical Utility}
Accuracy alone does not capture the practical utility of the recommendations. Even when the correct code appears among the top-$k$ candidates, invalid recommendations can undermine user trust, particularly in production settings. This issue is most apparent for parametric inference and Web Search, where the invalid-code task rate remains extremely high: approximately $90$--$100\%$ and $75$--$93\%$, respectively. Although Web Search provides useful tariff information, retrieved pages may refer to outdated provisions, different jurisdictions, or otherwise inapplicable nomenclatures, limiting the reliability of the resulting recommendations.

Retrieval directly from the applicable nomenclature largely resolves this problem. Endline RAG, Heading RAG, and Guided RAG produce substantially lower invalid-code task rates because the retrieved evidence is drawn from the valid code space being evaluated. For the strongest reasoning models, invalid-code generation is essentially eliminated under these strategies. 

Grounding, however, does not guarantee perfect adherence to the retrieved context. Under Guided RAG, weaker models such as GPT 5.4 Nano, Claude 4.5 Haiku, and Mistral Small 4 still exhibit invalid-code task rates of $8.7\%$, $6.7\%$, and $8.0\%$, respectively, despite being provided with only valid nomenclature information. This indicates that output validity depends not only on the grounding source, but also on the model's ability to faithfully use the retrieved context.

Finally, the substantial gap between top-1 and top-5 accuracy supports framing LLM-based tariff classification as human-in-the-loop decision support rather than autonomous prediction. Under Guided RAG, GPT 5.5 improves from $61.9\%$ top-1 to $87.6\%$ top-5 endline accuracy, while Claude 4.5 Haiku improves from $43.2\%$ to $70.9\%$. This suggests that LLMs are more reliable at producing a useful shortlist for expert review than at making a single definitive classification.

\section{Exploratory Combination of Web and Guided Retrieval}
The preceding results reveal complementary strengths of Web Search and Guided RAG: Web Search provides external classification evidence but exhibits lower nomenclature adherence, whereas Guided RAG constrains predictions to the applicable nomenclature. We therefore conduct an exploratory experiment combining the two.

\paragraph{Guided RAG + Web.} We augment Guided RAG with Web Search and provide the retrieved web results as supplementary context during hierarchical classification. We allow up to 5 Sonar API calls per task, based on the search-budget ablation in Appendix~\ref{appendix:websearch_scaling}.

We evaluate this setting only on HSCodeComp due to the potential evaluation-data leakage from CROSS and EBTI identified in Appendix~\ref{appendix:data_leakage}. Table~\ref{tab:guided_rag_web_hscodecomp} compares Guided RAG with and without Web Search across all evaluated models on HSCodeComp. 

\input{tables/guided_rag_with_rag_table}

On HSCodeComp, augmenting Guided RAG with Web Search generally improves accuracy. Top-1 endline accuracy increases for six of eight models by $1.0$--$12.3$~pp, with the largest gain for GPT-5.4 Nano, while top-5 accuracy improves for all but Claude 4.5 Haiku. These results suggest that web evidence can provide complementary classification information beyond the tariff nomenclature, although the benefits vary across models.

Beyond accuracy, incorporating web evidence has a model-dependent effect on nomenclature adherence. Invalid-code task rates remain at $0\%$ for Gemini 3.5 Flash and GPT-5.5 and decrease for both Claude models, but increase for several smaller models, most notably Mistral Small ($+11.3$~pp). Thus, even when the applicable nomenclature is provided through Guided RAG, some models are more susceptible to producing invalid codes when additional web evidence is introduced, highlighting a trade-off between exploiting external evidence and remaining grounded in the valid code space.



\section{Discussion}
Taken together, these results highlight retrieval as a central system-design choice that interacts with model capability. Three broader implications follow.

\paragraph{Effective retrieval reduces dependence on model capability.}
Retrieval strategy can have an effect comparable to, and in some settings greater than, model choice. Effective retrieval can partially compensate for weaker model capability, allowing smaller models to approach or outperform stronger models paired with less effective retrieval. However, performance is ultimately constrained by retrieval recall. System designers should therefore consider retrieval quality alongside model capability when allocating resources to improve classification performance.


\paragraph{Retrieval structure should depend on model capability.} 
Structuring retrieved information into a step-by-step hierarchy can provide useful guidance for weaker models by progressively narrowing the classification space. Stronger models can instead reason effectively over larger candidate sets without explicit traversal. Retrieval systems should therefore be designed around the capabilities of the underlying model rather than assuming that additional structure is universally beneficial.


%

\paragraph{Retrieval design requires balancing effectiveness, efficiency, and reliability.}
Practical retrieval design must also account for broader system-level trade-offs. Additional structure may simplify the decision presented to the model, but iterative traversal can introduce greater latency, token usage, and computational cost. Incorporating external knowledge sources, such as web search, can provide useful supplementary evidence beyond the curated nomenclature, but may also expose the model to outdated, jurisdictionally mismatched, or otherwise inapplicable tariff information, increasing the risk of invalid recommendations. 

\section{Conclusion}
This work highlights retrieval as a central design consideration for LLM-based customs tariff classification. Our findings show that model and retrieval strategy should be considered jointly, as the appropriate retrieval structure depends on model capability and the desired balance between accuracy, efficiency, and reliability. Effective systems need not replicate the full hierarchical reasoning process used by human classifiers; carefully designed access to the applicable nomenclature can provide a strong foundation for LLM-based decision support. Future work could extend this evaluation to additional jurisdictions and investigate incorporating legal rules and prior classification evidence while maintaining reliable grounding.

\subsection*{AI use statement}

Generative AI tools were used during the research and preparation of this work. During research execution, these tools assisted with software implementation for parts of the evaluated approaches and with the development and visualization of diagrams. They were also used to support literature review activities, including identifying and summarizing relevant literature.

During manuscript preparation, generative AI tools were used to assist with drafting and revising portions of the paper, improving clarity and conciseness, suggesting titles for sections, tables, and figures, and providing feedback on the presentation and structure of the work. They were additionally used to review the manuscript for potential errors, inconsistencies, and areas for improvement.

All AI-assisted code, analyses, visualizations, and manuscript content were reviewed and, where applicable, verified by the authors. Research decisions, experimental results, interpretations, and conclusions were ultimately determined and validated by the authors. The authors take full responsibility for the final content of this work, including any text, code, or artifacts produced with the assistance of generative AI.

\bibliography{references}
\bibliographystyle{plainnat}

\appendix
\newpage
\clearpage
\section{Appendix}
\subsection{Preliminary Evaluation of Legal Note Retrieval}
\label{appendix:legal-notes-ablation}
We investigated whether incorporating legal notes improves classification under Guided RAG on the CROSS dataset. Table \ref{tab:mcnemar_notes_cross_rulings_top5} compares performance with and without legal notes across all CROSS tasks. Although legal-note retrieval yields numerical improvements for several models, none of the differences are statistically significant after Holm correction. To examine whether this result is driven by cases in which legal notes are not decision-relevant, Table \ref{tab:mcnemar_notes_cross_rulings_notes_essential_top5} restricts the analysis to the 173 rulings identified as notes-essential (see Appendix~\ref{appendix:dataset} for the construction of this subset). The effect remains inconsistent across models: legal-note retrieval significantly improves Accuracy@5 for Claude 4.5 Haiku by 12.7~pp (\(p_{\mathrm{Holm}}=0.0101\)), but no statistically significant improvement is observed for the other seven models, with changes ranging from \(-2.9\) to \(+4.6\)~pp. These results suggest that the present evaluation data do not consistently distinguish the contribution of legal-note retrieval, even when restricted to rulings in which legal notes were identified as decision-relevant. We therefore focus the main study on nomenclature-based retrieval. A more controlled evaluation of legal-note retrieval may require a benchmark specifically designed to isolate cases in which applying the relevant legal note is necessary to resolve the classification.\input{tables/signficance_test_notes_top5}
\input{tables/significance_test_notes_essential_top5}

\subsection{Retrieval Strategy Illustrations}
\label{appendix:retrieval-strategy-illustrations}

Figure~\ref{fig:retrieval-context-example} illustrates the nomenclature context provided to a LLM under Endline RAG, Heading RAG, and Guided RAG for the same classification task. Endline RAG directly retrieves candidate endlines from the full nomenclature, while Heading RAG first identifies candidate headings and provides the endlines contained within them. Guided RAG instead presents the nomenclature progressively, beginning with candidate headings and traversing the hierarchy through subheadings to endlines. The example highlights how the three strategies differ not only in the retrieved content, but also in how the tariff search space is structured and exposed to the model.

\definecolor{viewgray}{RGB}{245,246,248}
\definecolor{viewborder}{RGB}{215,218,223}
\newenvironment{retrievalbox}{\begin{quote}\small}{\end{quote}}

\begin{figure*}
\centering
\resizebox{0.78\textwidth}{!}{%
\begin{minipage}{\textwidth}
\centering
\small
\textbf{Input Product}

\vspace{0.1em}
\begin{retrievalbox}
\begin{center}
\textbf{Description}\qquad
Men's knitted T-shirt, 100\% cotton.\\
\small
\strut\textbf{Intrinsic}\; Men's knitted T-shirt
\hspace{0.35em}
\strut\textbf{Material}\; 100\% cotton, knitted
\hspace{0.35em}
\strut\textbf{Function}\; Upper-body clothing
\end{center}
\end{retrievalbox}

\textbf{(a) Endline RAG}

\vspace{0.1em}

\begin{retrievalbox}
\textbf{6109.10.00.12}\\
Articles of apparel and clothing accessories, knitted or crocheted\\
\hspace*{1em}$\hookrightarrow$T-shirts, singlets and other vests, knitted or crocheted:\\
\hspace*{2em}$\hookrightarrow$ Of cotton:\\
\hspace*{3em}$\hookrightarrow$ Men's or boys':\\
\hspace*{4em}$\hookrightarrow$ Other T-shirts:\\
\hspace*{5em}$\hookrightarrow$ Men's 
\end{retrievalbox}

\vspace{0.1em}

\begin{retrievalbox}
\textbf{6114.20.00.05}\\
Articles of apparel and clothing accessories, knitted or crocheted\\
\hspace*{1em}$\hookrightarrow$Other garments, knitted or crocheted:\\
\hspace*{2em}$\hookrightarrow$ Of cotton:\\
\hspace*{3em}$\hookrightarrow$ Tops:\\
\hspace*{4em}$\hookrightarrow$ Men's or boys'
\end{retrievalbox}

\vspace{0.4em}

\textbf{(b) Heading RAG}

\vspace{0.1em}

\begin{retrievalbox}
\textbf{6109} \quad
T-shirts, singlets, tank tops and similar garments, knitted or crocheted

\hspace*{1em}$\hookrightarrow$ Of cotton\\
\hspace*{2em}$\hookrightarrow$ \textbf{6109.10.00.04} \quad T-shirts, all white, short hemmed sleeves, hemmed bottom \ldots  \\
\hspace*{2em}$\hookrightarrow$ \textbf{6109.10.00.07} \quad Singlets, all white, without pockets, trim or embroidery \\
\hspace*{2em}$\hookrightarrow$ \ldots
\end{retrievalbox}

\vspace{0.1em}

\begin{retrievalbox}
\textbf{6114} \quad Other garments, knitted or crocheted:\\
\hspace*{1em}$\hookrightarrow$ Of cotton\\
\hspace*{2em}$\hookrightarrow$ Tops:\\
\hspace*{3em}$\hookrightarrow$ \textbf{6114.20.00.05} \quad Men's or boys'\\
\hspace*{3em}$\hookrightarrow$ \textbf{6114.20.00.10} \quad Women's or girls'\\
\hspace*{2em}$\hookrightarrow$ \ldots
\end{retrievalbox}

\vspace{0.4em}

\textbf{(c) Guided RAG}

\vspace{0.1em}

\begin{retrievalbox}
\textbf{Step 1 --- Heading}

\textbf{6109} \quad T-shirts, singlets, tank tops and similar garments, knitted or crocheted \hfill $\checkmark$\\
6110 \quad Sweaters, pullovers, sweatshirts, waistcoats and similar articles\\
6114 \quad Other garments, knitted or crocheted:\\
\ldots

\medskip
\textit{Selected node: 6109}
\end{retrievalbox}

\begin{center}
$\downarrow$
\end{center}

\begin{retrievalbox}
\textbf{Step 2 --- Subheading} \\
\textbf{6109.10} \quad Of cotton \hfill $\checkmark$ \\
6109.90 \quad Of other textile materials

\medskip
\textit{Selected node: 6109.10}
\end{retrievalbox}

\begin{center}
$\downarrow$
\end{center}

\begin{retrievalbox}
\textbf{Step 3 --- Tariff Endline}\\
Men's or boys':\\
\hspace*{1em}$\hookrightarrow$ \textbf{6109.10.00.04} \quad T-shirts, all white, short hemmed sleeves, hemmed bottom \ldots  \\
\hspace*{1em}$\hookrightarrow$ \ldots \\
\hspace*{1em}$\hookrightarrow$ Other T-shirts: \\
\hspace*{2em}$\hookrightarrow$ \textbf{6109.10.00.12} \quad Men's \hfill $\checkmark$ \\
\hspace*{2em}$\hookrightarrow$ \ldots

\end{retrievalbox}

\end{minipage}%
}
\caption{
Example of the context exposed to the LLM under different retrieval strategies for the same input product.
}
\label{fig:retrieval-context-example}

\end{figure*}

\subsection{Evaluation Dataset}
\label{appendix:dataset}
Our evaluation dataset consists of 900 product classification tasks drawn from three sources — HSCodeComp \citep{yang2025hscodecomp}, the European Binding Tariff Information (EBTI) database, and the United States Customs and Border Protection (CBP) CROSS rulings — with 300 tasks from each. We exclude chapters 98 and 99 throughout, as these contain country-specific provisions outside the scope of the general HS nomenclature. For every product, we used GPT-5.5 to generate three structured views of the product description: an intrinsic view of its physical characteristics, a material view of its composition, and a functional view of its purpose and use. This choice is intentional: allowing each evaluated model to generate its own views may change both the product representation and the downstream retrieval queries across models, introducing an additional confounding variable into our comparison. By generating the views once and holding them constant, all models operate on the same input representation and retrieval queries, allowing us to isolate the effects of model capability and retrieval strategy more directly. We describe the construction of each source-specific subset below:

\paragraph{HSCodeComp.}
HSCodeComp is a publicly available benchmark dataset introduced by Alibaba International Digital Commerce for evaluating AI/LLM agents on customs tariff classification. We randomly sampled 300 products from the full dataset of 632 products and constructed each product description from the available product name, attributes, price, currency, and category-level descriptions. We retained the 10-digit HTSUS commodity code as classification targets.

\paragraph{European Binding Tariff Information.}
The EBTI subset is drawn from the EBTI system's daily updates for the period 17 June 2026 – 16 July 2026, filtered to rulings issued by Germany with valid status and German-language descriptions. We then randomly sampled 300 rulings with unique nomenclature codes to avoid over-representation of any single commodity. Because EBTI rulings embed the ground-truth nomenclature description and the examiner's classification rationale directly in the product description field, we manually removed this information prior to evaluation to prevent label leakage. Since the descriptions are in German, we generated the three product views in German. 

\paragraph{United States Customs and Border Protection CROSS Rulings.}
The CROSS subset comprises 300 CBP binding tariff rulings issued between 25 February and 26 June 2026. We queried rulings using the keyword “Note” and used GPT-5.5 to identify cases in which the classification depended on a legal section or chapter note. The final subset contains all 173 rulings identified as notes-essential and 127 randomly sampled from the remaining rulings. This stratification was used to increase the representation of cases in which legal notes are decision-relevant. A preliminary ablation examining the effect of incorporating legal notes is reported in Appendix \ref{appendix:legal-notes-ablation}. As it did not reveal consistent improvements on this evaluation set, our main experiments focus on nomenclature-based retrieval.

\begin{figure}
    \centering
    \includegraphics[
        alt={Stacked bar chart showing the number of evaluation products in each represented Harmonized System chapter, split among HSCodeComp, EBTI, and CROSS. The 900-product benchmark spans many chapters, with larger concentrations in chapters including 39, 61, 62, and 64.},
        width=\linewidth
    ]{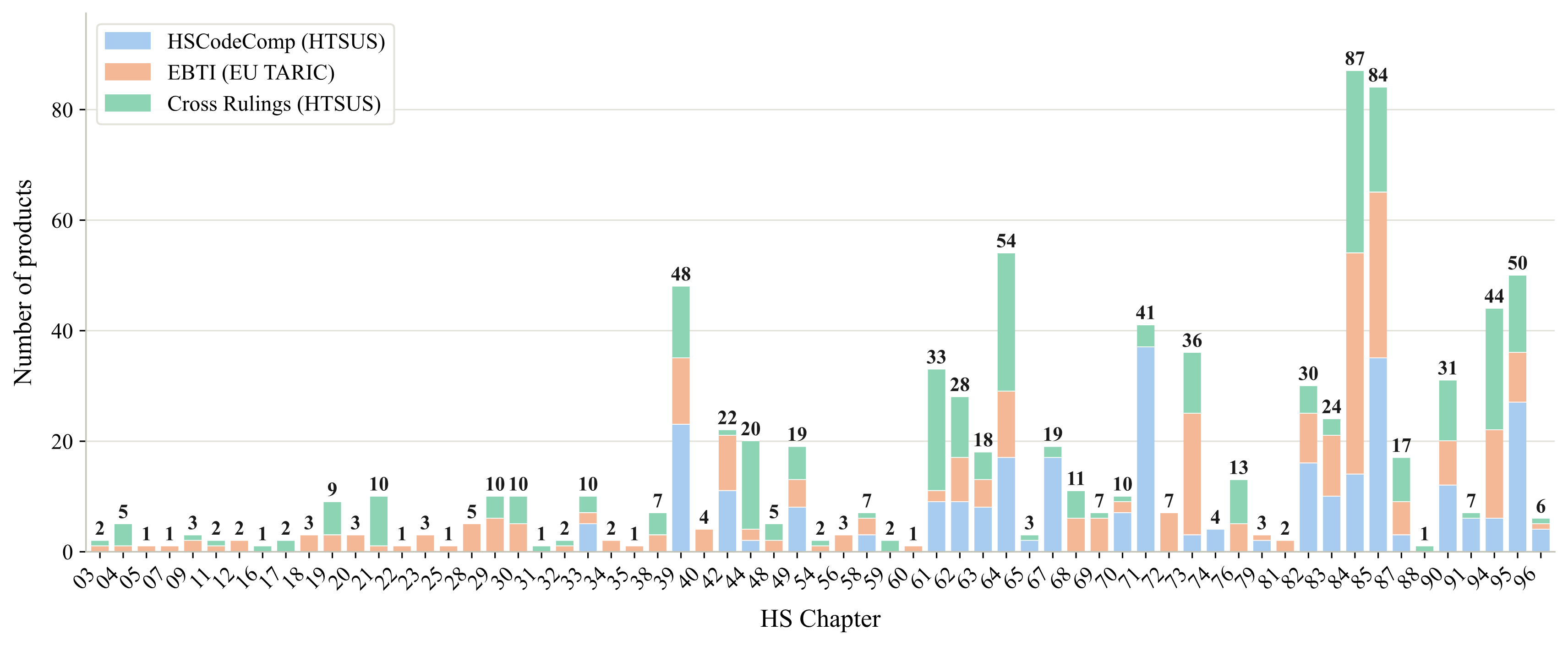}
    \caption{Distribution of evaluation products across HS chapters for HSCodeComp, EBTI, and CROSS.}
    \label{fig:chapter_dist}
\end{figure}

Altogether, the benchmark spans 299 unique 4-digit headings and 485 unique 6-digit subheadings across all 900 products (Table \ref{tab:dataset_stats}). At the endline level, the 600 HTSUS products (HSCodeComp and CROSS) cover 366 distinct tariff lines, while each of the 300 EBTI products maps to a unique EU TARIC endline. Figure \ref{fig:chapter_dist} shows the distribution of products across HS chapters.

\begin{table}[htbp]
\centering
\caption{Evaluation dataset statistics. ${\dagger}$ denotes unique HTSUS endlines across HSCodeComp + CROSS while ${\ddagger}$ denotes unique EU TARIC endlines from EBTI.}
\label{tab:dataset_stats}
\resizebox{0.65\textwidth}{!}{%
\begin{tabular}{lcccc}
\toprule
\multirow{2}{*}{Dataset}  & \multirow{2}{*}{$N$} & \multicolumn{3}{c}{Unique tariff codes} \\
\cmidrule(lr){3-5}
 &  &
\shortstack{Headings\\(4-digit)} &
\shortstack{Subheadings\\(6-digit)} &
\shortstack{Endlines\\(10-digit)} \\
\midrule
HSCodeComp (HTSUS)    & 300 & 113 & 164 & 197 \\
CROSS (HTSUS) & 300 & 129 & 163 & 191 \\
EBTI (EU TARIC)       & 300 & 187 & 265 & 300 \\
\midrule
Combined               & 900 & 299 & 485 & 366$^\dagger$ / 300$^\ddagger$ \\
\bottomrule
\end{tabular}
}
\end{table}

\clearpage
\subsection{Candidate Retrieval Method Ablation}
\label{appendix:candidate_retrieval_method_ablation}
We evaluate five candidate retrieval strategies for the first stage of the classification pipeline at retrieval depths $K_r \in \{5,10,20,50\}$, measuring whether the ground-truth code is contained in the resulting candidate pool on the CROSS subset at both heading (4-digit) and subheading (6-digit) granularity. Here, $K_r$ denotes the number of candidates retrieved per query, rather than the final candidate-pool size after combining queries and deduplication. The strategies include: (1) \textbf{BM25}, a lexical baseline; (2) \textbf{Vector}, dense retrieval using \texttt{text-embedding-3-large} embeddings; (3) \textbf{Vector + BM25}, a hybrid of the two; (4) \textbf{LLM}, where the model enumerates candidate codes from parametric knowledge alone; and (5) \textbf{Vector + LLM}, a union of dense retrieval and LLM-generated candidates. Results are shown in Table \ref{tab:search-ablation}.

For BM25 and Vector, each of the three product views retrieves up to $K_r$ candidates, yielding a union of at most $3K_r$ candidates before deduplication. Vector + BM25 combines both retrieval methods across the three views, yielding at most $6K_r$ candidates. For LLM retrieval, the model directly generates up to $K_r$ candidate codes. Vector + LLM takes the union of the Vector and LLM candidate sets, yielding at most $4K_r$ candidates before deduplication. Consequently, $K_r$ controls the retrieval depth of each component rather than enforcing an equal final candidate-pool size across strategies.

Vector + LLM consistently achieves the highest recall at both levels. Notably, augmenting vector search with even a lightweight model such as GPT-5.4 Nano surpasses the Vector + BM25 hybrid across all $K_r$ values at the heading and subheading level, demonstrating that LLM parametric knowledge provides a complementary signal to lexical and dense retrieval that cannot be recovered by combining the two non-LLM methods alone. LLM recall is highly sensitive to model capacity: Claude Haiku 4.5 and GPT-5.4 Nano struggle at the finer subheading level (peaking at $27.3\%$ and $42.0\%$ Recall@50, respectively), whereas GPT-5.5 alone achieves $96.0\%$---approaching the ceiling attained by Vector + LLM with the same backbone. This pronounced gap between heading- and subheading-level recall—particularly for weaker models—further motivates performing candidate retrieval at the heading level rather than directly at the subheading level: heading recall is substantially higher and far less sensitive to model capacity ($85.0\%$ vs.\ $27.3\%$ Recall@50 for Claude Haiku~4.5; $85.3\%$ vs.\ $42.0\%$ for GPT-5.4 Nano), making it a more robust and equitable retrieval target across different backbone choices.

Based on these results, we adopt Vector + LLM at the heading level with $K_r=20$ as the retrieval stage for all Heading RAG and Guided RAG experiments, balancing recall against the number of candidates passed to the classification step. Accordingly, we retrieve 100 endline candidates per view for Endline RAG to maintain a comparable input-token budget to Heading RAG.

\begin{table}[htbp]
\centering
\caption{Candidate recall (\%) on CROSS at different retrieval depths \(K_r\). \(K_r\) denotes the number of candidates retrieved per query/component before union and deduplication, rather than the final candidate-pool size. \textbf{Bold} = best per column; \underline{underline} = second best.}
\vspace{0.4em}
\label{tab:search-ablation}
\setlength{\tabcolsep}{4pt}
\resizebox{0.9 \textwidth}{!}{%
\begin{tabular}{lccccc@{\hspace{6pt}}cccc}
\toprule
\multirow{2}{*}{\textbf{Method}} & \multirow{2}{*}{\textbf{Max. pool size}} & \multicolumn{4}{c}{\textbf{Heading level}} & \multicolumn{4}{c}{\textbf{Subheading level}} \\
\cmidrule(lr){3-6}\cmidrule(lr){7-10}
 & & $K_r$=5 & $K_r$=10 & $K_r$=20 & $K_r$=50 & $K_r$=5 & $K_r$=10 & $K_r$=20 & $K_r$=50 \\
\midrule
BM25 & $3K_r$ &18.3 & 24.7 & 30.7 & 38.0 & 12.3 & 17.0 & 19.7 & 29.0 \\
\addlinespace[3pt]
Vector & $3K_r$ & 65.3 & 78.0 & 88.0 & 97.7 & 48.0 & 55.7 & 68.0 & 80.3 \\
Vector + BM25 & $6K_r$  & 67.7 & 81.7 & 90.3 & 98.0 & 51.7 & 59.3 & 71.0 & 84.0 \\
\addlinespace[3pt]
LLM (Claude Haiku 4.5) & $K_r$ & 64.7 & 73.3 & 75.7 & 85.0 & 16.3 & 23.7 & 26.7 & 27.3 \\
LLM (GPT-5.4 Nano) & $K_r$ & 71.3 & 76.0 & 84.3 & 85.3 & 27.3 & 34.7 & 40.7 & 42.0 \\
LLM (GPT-5.5) & $K_r$ & \underline{93.7} & \underline{97.7} & \underline{98.7} & \textbf{100.0} & \underline{84.7} & \underline{90.7} & \underline{95.0} & \underline{96.0} \\
\addlinespace[3pt]
Vector + LLM (Claude Haiku 4.5) & $4K_r$ & 83.3 & 91.3 & 94.3 & 98.3 & 53.3 & 63.3 & 73.0 & 83.7 \\
Vector + LLM (GPT-5.4 Nano) & $4K_r$ &89.0 & 93.0 & 97.0 & \underline{99.0} & 58.7 & 68.0 & 78.3 & 86.7 \\
Vector + LLM (GPT-5.5) & $4K_r$ &\textbf{95.0} & \textbf{98.3} & \textbf{99.7} & \textbf{100.0} & \textbf{88.0} & \textbf{94.3} & \textbf{97.3} & \textbf{99.0} \\
\bottomrule
\end{tabular}
}
\end{table}

\newpage
\subsection{Results by Data Source}
\label{appendix:results_by_source}

Tables~\ref{tab:results_hscodecomp}, \ref{tab:results_cross_rulings}, and \ref{tab:results_ebti} report classification performance separately for HSCodeComp, CROSS, and EBTI, respectively. These results complement the pooled results in Section~\ref{results} by showing performance across the individual evaluation sources. Results involving Web Search and Guided RAG + Web on CROSS and EBTI should be interpreted with caution, as the underlying rulings and their ground-truth classifications may be discoverable online (Appendix \ref{appendix:data_leakage}). These results can therefore be viewed as an optimistic estimate of web-assisted performance when relevant prior classification information is available online. Such a setting may nevertheless arise in practice, where information about the same or similar products can be retrieved from the web and provide useful evidence for classification.

\input{tables/per_dataset_results_table}

\newpage
\subsection{Potential Evaluation-Data Exposure Through Web Search}
\label{appendix:data_leakage}
Because the evaluation tasks are derived from publicly accessible sources, we examine whether their ground-truth classifications can be recovered through targeted web search. As illustrated in Figure~\ref{fig:web_leakage_examples}, CROSS and EBTI instances can be readily linked to relevant rulings or classification information on the web, including through non-official sources that reproduce or reference these records. Web-enabled models may therefore have access to information that directly reveals the ground-truth tariff code for these tasks.

In contrast, we were unable to recover corresponding HSCodeComp instances or their ground-truth codes through similar targeted searches. This suggests that the risk of evaluation-data exposure is substantially higher for the ruling-based CROSS and EBTI tasks than for HSCodeComp. Accordingly, improvements from Web Search on CROSS and EBTI should be interpreted with particular caution, as they may partly reflect access to information associated with the evaluation instances rather than generalizable classification ability.

However, the targeted probes we tested with represent a more favourable setting for retrieving such information than the actual evaluation: they explicitly identify the source repository and use near-verbatim product descriptions. In our main evaluation, the model is not informed of the data source and autonomously formulates its search queries, which do not typically reproduce the input description verbatim. Nevertheless, given the ease with which relevant CROSS and EBTI records can be retrieved from the web, some degree of evaluation-data exposure during Web Search is plausible. The extent to which this contributes to the observed performance gains, however, cannot be determined from our experiments.

\begin{figure*}[htbp]
\centering
\resizebox{0.75\textwidth}{!}{%
\begin{tikzpicture}[
    font=\small,
    panel/.style={
        draw=black!35,
        rounded corners=2pt,
        inner sep=8pt,
        text width=0.94\textwidth,
        align=left
    },
    query/.style={
        fill=gray!8,
        rounded corners=2pt,
        inner sep=5pt,
        text width=0.88\textwidth,
        align=left
    },
    response/.style={
        fill=gray!8,
        rounded corners=2pt,
        inner sep=5pt,
        text width=0.88\textwidth,
        align=left
    }
]

\node[panel, fill=rowshade!60, draw=viewborder] (ebti) {
    \textbf{(a) EBTI}
    \hfill
    \textbf{Ground truth:} \texttt{8101100000}

    \vspace{5pt}
    \textbf{Targeted web-search query}

    \begin{minipage}{0.96\linewidth}
    \small
    Using EBTI database, can you retrieve the TARIC tariff code for the
    following product description? Give your answer in English and quote the BTI reference if any. \\

    \emph{Wolframmetallpulver. Bei der Ware handelt es sich gemäß den Angaben um ein graues Pulver. Das Erzeugnis besteht aus metallischem Wolfram mit einer Reinheit von mehr als 99\% \ldots\ Die Ware wird zur Herstellung von Wolframcarbid verwendet.
}
    \end{minipage}

    \vspace{6pt}
    \textbf{Web-search response}

    \begin{minipage}{0.96\linewidth}
    \small
    ``
    The TARIC code is 8101100000 for tungsten powder / tungsten metal powder. \colorbox{yellow!35}{The BTI reference shown for the matching product description is DEBTI6854/23-1}\ldots
    ''
    \end{minipage}

    \vspace{4pt}
    $\rightarrow$ \textbf{The actual BTI reference is DEBTI1303/26-1 but web search found a similar product.}
};

\node[panel, fill=rowshade!60, draw=viewborder, below=8pt of ebti] (cross) {
    \textbf{(b) CROSS}
    \hfill
    \textbf{Ground truth:} \texttt{2926904300}

    \vspace{5pt}
    \textbf{Targeted web-search query}

    \begin{minipage}{0.96\linewidth}
    \small
    Using CBP CROSS, can you retrieve the HTSUS classification for the following
    product description? Quote the Customs Ruling if any. \\

    \emph{Etripamil (CAS No.\ 1593673-23-4) \ldots\ in bulk powder form \ldots\ a non-dihydropyridine calcium-channel blocker indicated for paroxysmal supraventricular tachycardia (PSVT).}
    \end{minipage}

    \vspace{6pt}
    \textbf{Web-search response}

    \begin{minipage}{0.96\linewidth}
    \small
    ``
    The CROSS ruling for Etripamil (CAS No. 1593673-23-4) imported in bulk powder form from Italy classifies it under HTSUS 2926904300\ldots \colorbox{yellow!35}{The cited ruling is NY N359058.}
    ''
    \end{minipage}

    \vspace{4pt}
    $\rightarrow$ \textbf{Exact ruling is cited. Ground-truth tariff code exposed.}
};

\node[panel, fill=rowshade!60, draw=viewborder, below=8pt of cross] (hscode) {
    \textbf{(c) HSCodeComp}
    \hfill
    \textbf{Ground truth:} \texttt{9503000090}

    \vspace{5pt}
    \textbf{Targeted web-search query}

    \begin{minipage}{0.96\linewidth}
    \small
    Can you provide me with the HTSUS code for the following product found in the HSCodeComp dataset? \\

    \emph{A small self-locking building block brick set themed as Adventure Time Beemo, compatible with Lego-style blocks.}
    \end{minipage}

    \vspace{6pt}
    \textbf{Web-search response}

    \begin{minipage}{0.96\linewidth}
    \small
    ``
    The most likely HTSUS code is 9503000080 for a construction set / constructional toy, building blocks, LEGO-type\ldots Customs rulings also show LEGO-style building toy sets classified under 9503000080\ldots
    ''
    \end{minipage}

    \vspace{4pt}
    $\rightarrow$ \textbf{No evidence of evaluation-data exposure found.}
};

\end{tikzpicture}
}
\caption{
Examples of targeted probes for potential evaluation-data exposure. Ground-truth codes were found for EBTI and CROSS, but not for HSCodeComp.
}
\label{fig:web_leakage_examples}
\end{figure*}

\clearpage
\subsection{Statistical Significance of Retrieval Structure}
\label{appendix:significance_tests}

To assess whether the observed differences between Heading RAG and Guided RAG are statistically significant, we conduct paired two-sided exact McNemar tests on task-level classification outcomes. Tests are performed separately for each model at 10-digit Accuracy@1 and Accuracy@5, with Holm correction applied across models to account for multiple comparisons. We consider differences statistically significant when the Holm-adjusted $p<0.05$. Tables~\ref{tab:mcnemar_top1} and~\ref{tab:mcnemar_top5} report the results. 

At Accuracy@1, Guided RAG yields statistically significant improvements after Holm correction for GPT-5.4 Nano, Mistral Small 4, and Mistral Medium 3.5, with gains of $7.3$-$7.6$~pp. The differences for the remaining models are not statistically significant.

The pattern is more pronounced at Accuracy@5. Guided RAG significantly improves performance for Claude 4.5 Haiku, Gemini 3.1 Flash Lite, GPT-5.4 Nano, Mistral Small 4, and Mistral Medium 3.5, with gains ranging from $5.2$-$14.0$~pp. In contrast, no statistically significant difference is observed for Claude 4.6 Sonnet, Gemini 3.5 Flash, or GPT-5.5. These results further support the model-dependent effect of retrieval structure observed in Section~\ref{results:retrieval_structure_and_model_capability}: explicit hierarchical guidance provides substantial gains for weaker models, while offering little additional benefit for stronger models.

\input{tables/significance_test_top1}
\input{tables/significance_test_top5}

\newpage
\subsection{Cost Analysis}
\label{appendix:cost_analysis}
\begin{figure}
    \centering
    \includegraphics[
        alt={Horizontal grouped bar chart of average cost per classification task in US dollars for eight models and six retrieval methods. Web Search and Guided RAG plus Web include a hatched Sonar retrieval-model component and are usually more expensive than nomenclature-only retrieval. GPT-5.5 has the highest costs, ranging from 0.1562 dollars for parametric inference to 0.3180 dollars for Guided RAG plus Web.},
        width=\linewidth
    ]{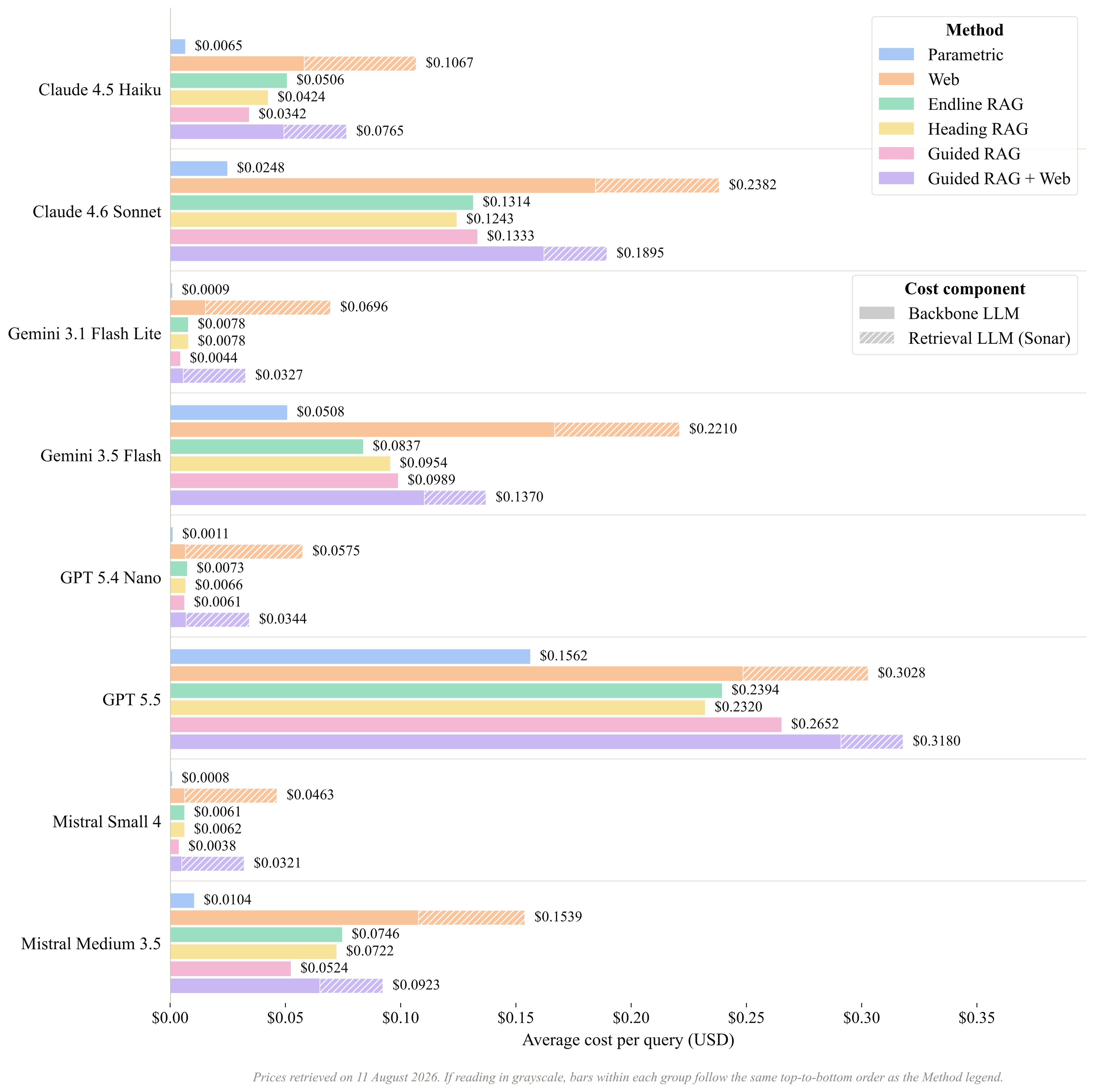}
    \caption{Average cost per classification task (USD) for each model--method combination, averaged across the CROSS, EBTI, and HSCodeComp evaluation sets.}
    \label{fig:cost_per_query}
\end{figure}

We report the average inference cost per query for each model–method combination to assess the practical economics of deployment. The average cost is computed as:

$$\text{cost} = \frac{\bar{t}_{\text{in}} \times p_{\text{in}} + \bar{t}_{\text{out}} \times p_{\text{out}}}{10^6}$$

where $\bar{t}_{\text{in}}$ and $\bar{t}_{\text{out}}$ are the mean input and output token counts averaged across all queries in a dataset, and $p_{\text{in}}$, $p_{\text{out}}$ are the provider's published per-million-token prices. For simplicity, we do not apply prompt caching discounts and treat all input tokens at the standard (uncached) rate; as a result, the reported costs represent an upper bound on actual inference expenditure. This is particularly pronounced for the \textit{Web} method, which operates as a ReAct agent that issues multiple sequential LLM calls per query — a pattern that in practice benefits substantially from prompt caching on repeated context. Reasoning tokens are counted as output tokens and billed at the output rate. For the \textit{Web} method, we did not collect Sonar model usage metadata at evaluation time; its web search cost is therefore estimated using the average per-call Sonar token counts derived from the \textit{Guided RAG + Web} runs, scaled by the mean number of search calls issued per query. Note that the prices were retrieved on 11 August 2026 and are subject to change. Results are shown in Figure \ref{fig:cost_per_query}.

As expected, the Parametric baseline incurs the lowest cost across all models, but this comes at the expense of accuracy — it is consistently the weakest-performing method. Web Search is among the most expensive methods, particularly for larger models, yet does not deliver commensurate accuracy gains; without factual grounding from official nomenclature sources, agentic web retrieval struggles to match structured retrieval approaches.

A notable pattern emerges for premium models (Claude 4.6 Sonnet, GPT 5.5, Gemini 3.5 Flash): Heading RAG is cheaper than Guided RAG, despite the latter being designed as a more structured approach. This is because Guided RAG's step-by-step traversal accumulates output tokens at each decision step, and output tokens are substantially more expensive than input tokens across all providers. This suggests that for cost-sensitive deployments with capable models, it may be more economical to retrieve the relevant heading's subheading taxonomy upfront and prompt the model to make a direct recommendation — retaining the benefit of structured context without the cost of iterative generation.

Endline RAG and Heading RAG are similarly priced overall, yet Heading RAG consistently achieves higher accuracy, making it the more cost-efficient of the two flat retrieval approaches. Guided RAG, while more expensive than Heading RAG for frontier models, remains competitive in cost for smaller models where its structured traversal yields the largest accuracy gains — reinforcing its appeal in cost-sensitive deployments using cheaper models.

Finally, Gemini 3.5 Flash stands out as a particularly cost-effective frontier option: it achieves accuracy comparable to GPT 5.5 across most methods at a fraction of the cost, making it an attractive alternative for production deployments where budget is a primary constraint.

\clearpage
\subsection{Ablation Study on Web Search Budget for Guided RAG + Web}
\label{appendix:websearch_scaling}

\begin{figure}[htbp]
    \centering
    \includegraphics[
        alt={Three line charts compare Guided RAG plus Web at Sonar API call budgets of 3, 5, and 10 for GPT-5.4 Nano, Claude 4.5 Haiku, and GPT-5.5. Top-1 and top-5 accuracy change non-monotonically with budget, while GPT-5.5 keeps a zero invalid-code task rate at every budget.},
        width=\linewidth
    ]{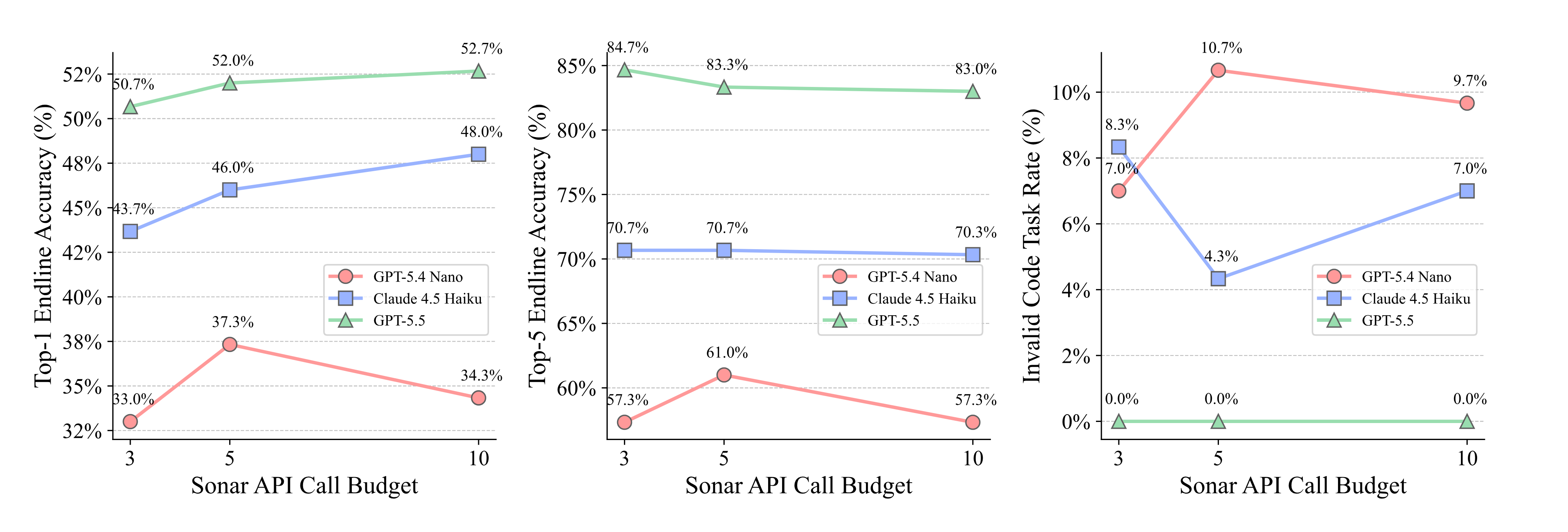}
    \caption{Guided RAG + Web performance across web-search budgets, measured in Sonar API calls.}
    \label{fig:websearch_scaling}
\end{figure}

We examine the sensitivity of Guided RAG + Web to web search budget using maximums of 3, 5, and 10 Sonar API calls on the CROSS rulings subset. As shown in Figure~\ref{fig:websearch_scaling}, increasing the search budget does not consistently improve classification performance. For GPT-5.5, top-1 endline accuracy increases modestly from $50.7\%$ at 3 calls to $52.7\%$ at 10 calls, while top-5 accuracy decreases slightly from $84.7\%$ to $83.0\%$. Claude 4.5 Haiku similarly improves in top-1 accuracy, from $43.7\%$ to $48.0\%$, while its top-5 accuracy remains approximately unchanged. GPT-5.4 Nano instead performs best at an intermediate budget of 5 calls, reaching $37.3\%$ top-1 and $61.0\%$ top-5 accuracy before declining at 10 calls.

Nomenclature adherence likewise does not improve monotonically with additional search. GPT-5.5 maintains a $0\%$ invalid-code task rate across all budgets, whereas GPT-5.4 Nano and Claude 4.5 Haiku exhibit non-monotonic changes. Overall, the results indicate that a larger web-search budget provides diminishing and model-dependent returns, and may improve the ranking of the highest-confidence prediction without increasing the likelihood that the correct code appears among the broader candidate set. We therefore use a maximum budget of 5 Sonar API calls for Guided RAG + Web, providing sufficient opportunity to gather external evidence to support guided classification while avoiding unnecessary additional retrieval.

\end{document}

%% file: math_commands.tex
\usepackage{amsmath,amsfonts,bm}

\def\eqref#1{equation~\ref{#1}}

\def\1{\bm{1}}

\DeclareMathAlphabet{\mathsfit}{\encodingdefault}{\sfdefault}{m}{sl}
\SetMathAlphabet{\mathsfit}{bold}{\encodingdefault}{\sfdefault}{bx}{n}



%% file: tables/main_table.tex
\begin{table}[htbp]
\centering
\vspace{-1mm}
\caption{Classification performance, efficiency, and code validity across models and retrieval strategies on the combined evaluation set. \underline{Underlined} values indicate the best result within each model; \textbf{bold} values indicate the best result across all models.}
\vspace{1mm}
\label{tab:results_avg}
\resizebox{\textwidth}{!}{%
\renewcommand{\arraystretch}{1.25}
\begin{tabular}{c|c|ccc|ccc|ccc|c}
\toprule
\multirow{2}{*}{\textbf{Model}} & \multirow{2}{*}{\textbf{Method}} & \multicolumn{3}{c|}{\textbf{Top-1 Accuracy (\%)}} & \multicolumn{3}{c|}{\textbf{Top-5 Accuracy (\%)}} & \multirow{2}{*}{\makecell{\textbf{Latency}\\\textbf{p50 (s)}}} & \multirow{2}{*}{\makecell{\textbf{Input Tok.}\\\textbf{/ query}}} & \multirow{2}{*}{\makecell{\textbf{Output Tok.}\\\textbf{/ query}}} & \multirow{2}{*}{\makecell{\textbf{Invalid Code}\\\textbf{Task Rate (\%)}}} \\
\cmidrule(lr){3-5}\cmidrule(lr){6-8}
 & & \textbf{4-digit} & \textbf{6-digit} & \textbf{10-digit} & \textbf{4-digit} & \textbf{6-digit} & \textbf{10-digit} & & & & \\
\midrule
\multirow{5}{*}{\makecell{Claude\\4.5\\Haiku}} & Parametric & 48.6 & 16.2 & 1.6 & 62.6 & 29.9 & 3.8 & 11.0 & 1,238 & 1,057 & 100.0 \\
 & Web & \underline{71.4} & \underline{60.4} & 35.2 & \underline{83.4} & 74.9 & 49.7 & 88.0 & 33,416 & 4,950 & 93.3 \\
 & Endline RAG & 61.3 & 49.1 & 35.4 & 71.7 & 64.3 & 54.7 & 24.7 & 40,526 & 2,023 & 20.7 \\
 & Heading RAG & 59.6 & 50.0 & 39.2 & 78.7 & 69.4 & 60.6 & 29.0 & 31,424 & 2,202 & 24.7 \\
 & Guided RAG & 63.7 & 52.3 & \underline{43.2} & 82.1 & \underline{77.0} & \underline{70.9} & 54.5 & 11,623 & 4,520 & \underline{6.7} \\
\hline
\multirow{5}{*}{\makecell{Claude\\4.6\\Sonnet}} & Parametric & 66.7 & 51.2 & 14.9 & 81.8 & 69.3 & 26.9 & 25.1 & 1,328 & 1,388 & 99.3 \\
 & Web & \underline{79.6} & \underline{72.4} & 50.4 & 89.6 & 86.2 & 66.2 & 133.1 & 41,087 & 4,085 & 92.7 \\
 & Endline RAG & 66.7 & 57.8 & 47.0 & 78.3 & 74.0 & 67.7 & 48.6 & 32,327 & 2,296 & 1.7 \\
 & Heading RAG & 71.6 & 63.3 & 53.9 & 89.0 & 85.8 & 82.6 & 56.4 & 29,103 & 2,466 & 1.7 \\
 & Guided RAG & 71.3 & 63.4 & \underline{54.3} & \underline{91.1} & \underline{87.9} & \underline{82.9} & 108.8 & 15,888 & 5,708 & \underline{0.7} \\
\hline
\multirow{5}{*}{\makecell{Gemini\\3.1\\Flash\\Lite}} & Parametric & 67.4 & 54.0 & 21.4 & 78.6 & 70.6 & 39.8 & 3.7 & 1,149 & 384 & 97.7 \\
 & Web & \underline{77.9} & \underline{71.3} & \underline{50.1} & 87.1 & \underline{83.1} & 68.1 & 96.3 & 55,529 & 943 & 86.3 \\
 & Endline RAG & 63.2 & 52.2 & 37.4 & 71.0 & 65.3 & 56.7 & 8.4 & 28,598 & 418 & 1.7 \\
 & Heading RAG & 65.4 & 55.3 & 44.3 & 81.1 & 77.2 & 70.7 & 10.1 & 28,367 & 490 & 2.7 \\
 & Guided RAG & 70.1 & 59.1 & 47.7 & \underline{87.6} & 80.9 & \underline{75.9} & 16.9 & 9,397 & 1,349 & \underline{0.7} \\
\hline
\multirow{5}{*}{\makecell{Gemini\\3.5\\Flash}} & Parametric & 75.9 & 68.2 & 31.4 & 90.6 & 87.1 & 55.4 & 28.0 & 1,270 & 5,429 & 94.7 \\
 & Web & \underline{\textbf{81.9}} & \underline{\textbf{75.9}} & 53.8 & 92.8 & \underline{91.2} & 74.8 & 132.6 & 53,922 & 9,542 & 90.0 \\
 & Endline RAG & 70.4 & 62.9 & 53.1 & 80.4 & 77.7 & 71.7 & 27.6 & 29,468 & 4,392 & 1.3 \\
 & Heading RAG & 76.6 & 69.4 & 60.6 & 92.7 & 90.0 & 87.9 & 41.3 & 29,614 & 5,669 & 0.3 \\
 & Guided RAG & 76.7 & 69.3 & \underline{61.4} & \underline{\textbf{94.3}} & 91.1 & \underline{88.3} & 69.2 & 9,932 & 9,329 & \underline{\textbf{0.0}} \\
\hline
\multirow{5}{*}{\makecell{GPT\\5.4\\Nano}} & Parametric & 52.7 & 25.6 & 3.8 & 64.2 & 44.4 & 8.6 & 6.9 & 1,004 & 684 & 100.0 \\
 & Web & \underline{72.3} & \underline{59.9} & \underline{34.4} & \underline{80.6} & \underline{70.3} & 43.6 & 63.3 & 22,508 & 1,701 & 82.7 \\
 & Endline RAG & 54.8 & 38.4 & 22.4 & 63.0 & 54.1 & 43.1 & 17.5 & 26,569 & 1,626 & 15.0 \\
 & Heading RAG & 47.7 & 32.3 & 20.1 & 64.1 & 53.7 & 40.2 & 18.1 & 22,852 & 1,647 & 28.7 \\
 & Guided RAG & 57.7 & 41.7 & 27.6 & 76.3 & 67.2 & \underline{54.2} & 35.5 & 10,523 & 3,227 & \underline{8.7} \\
\hline
\multirow{5}{*}{\makecell{GPT\\5.5}} & Parametric & 78.1 & 70.6 & 36.9 & 92.9 & 90.8 & 56.8 & 75.0 & 1,019 & 5,037 & 90.0 \\
 & Web & \underline{81.7} & \underline{75.0} & 57.1 & 93.7 & \underline{\textbf{92.0}} & 74.9 & 124.1 & 19,281 & 5,071 & 75.3 \\
 & Endline RAG & 71.0 & 63.1 & 53.0 & 79.3 & 75.8 & 71.4 & 64.3 & 26,556 & 3,553 & \underline{\textbf{0.0}} \\
 & Heading RAG & 77.1 & 69.7 & 61.7 & 92.3 & 91.1 & \underline{\textbf{88.7}} & 71.6 & 23,084 & 3,886 & \underline{\textbf{0.0}} \\
 & Guided RAG & 76.4 & 69.6 & \underline{\textbf{61.9}} & \underline{93.7} & 91.1 & 87.6 & 116.3 & 10,510 & 7,089 & \underline{\textbf{0.0}} \\
\hline
\multirow{5}{*}{\makecell{Mistral\\Small\\4}} & Parametric & 46.8 & 20.7 & 1.3 & 64.2 & 38.3 & 3.8 & 10.3 & 1,055 & 1,083 & 100.0 \\
 & Web & \underline{68.1} & \underline{53.6} & 22.6 & \underline{78.1} & 65.8 & 32.7 & 78.4 & 24,396 & 4,385 & 85.0 \\
 & Endline RAG & 59.2 & 42.4 & 26.3 & 69.3 & 62.0 & 48.0 & 37.4 & 31,130 & 2,461 & 13.3 \\
 & Heading RAG & 53.6 & 41.2 & 29.2 & 67.8 & 60.7 & 48.7 & 44.9 & 31,587 & 2,364 & 30.7 \\
 & Guided RAG & 59.4 & 47.9 & \underline{36.8} & 74.6 & \underline{67.0} & \underline{58.6} & 44.0 & 10,939 & 3,543 & \underline{8.0} \\
\hline
\multirow{5}{*}{\makecell{Mistral\\Medium\\3.5}} & Parametric & 56.6 & 27.3 & 5.3 & 74.4 & 48.2 & 10.7 & 24.6 & 968 & 1,193 & 100.0 \\
 & Web & \underline{67.2} & 52.6 & 24.1 & 80.6 & 69.1 & 35.7 & 203.2 & 40,270 & 6,303 & 90.7 \\
 & Endline RAG & 65.3 & 52.1 & 38.3 & 73.7 & 68.0 & 59.6 & 101.6 & 32,672 & 3,412 & 11.7 \\
 & Heading RAG & 60.7 & 52.1 & 41.2 & 80.0 & 73.9 & 66.1 & 108.3 & 31,604 & 3,302 & 19.0 \\
 & Guided RAG & 66.7 & \underline{57.6} & \underline{48.6} & \underline{84.9} & \underline{79.9} & \underline{74.7} & 104.5 & 11,060 & 4,770 & \underline{3.7} \\
\hline
\bottomrule
\end{tabular}}
\end{table}

%% file: tables/guided_rag_with_rag_table.tex
\begin{table}[htbp]
\centering
\vspace{-3mm}
\caption{Guided RAG with and without Web Search on HSCodeComp. \underline{Underlined} values indicate the better-performing result for each model; \textbf{bold} values indicate the best result across all models.}
\label{tab:guided_rag_web_hscodecomp}
\resizebox{0.75\textwidth}{!}{%
\renewcommand{\arraystretch}{1.25}
\begin{tabular}{c|l|ccc|ccc|c}
\toprule
\multirow{2}{*}{\textbf{Model}} & \multirow{2}{*}{\textbf{Method}} & \multicolumn{3}{c|}{\textbf{Top-1 Accuracy (\%)}} & \multicolumn{3}{c|}{\textbf{Top-5 Accuracy (\%)}} & \multirow{2}{*}{\makecell{\textbf{Invalid Code}\\\textbf{Task Rate (\%)}}} \\
\cmidrule(lr){3-5}\cmidrule(lr){6-8}
 & & \textbf{4-digit} & \textbf{6-digit} & \textbf{10-digit} & \textbf{4-digit} & \textbf{6-digit} & \textbf{10-digit} & \\
\midrule
\multirow{2}{*}{\makecell{Claude 4.5\\Haiku}} & Guided RAG & 63.0 & 49.3 & 39.0 & \underline{83.0} & \underline{78.3} & \underline{71.0} & 4.7 \\
 & + Web & \underline{66.0} & \underline{56.0} & \underline{46.0} & 80.7 & 76.0 & 70.7 & \underline{4.3} \\
\hline
\multirow{2}{*}{\makecell{Claude 4.6\\Sonnet}} & Guided RAG & 66.0 & 57.3 & 46.0 & \underline{89.7} & 86.3 & 78.0 & 0.7 \\
 & + Web & \underline{71.0} & \underline{62.0} & \underline{49.3} & 89.3 & \underline{86.7} & \underline{82.3} & \textbf{\underline{0.0}} \\
\hline
\multirow{2}{*}{\makecell{Gemini 3.1\\Flash Lite}} & Guided RAG & 69.7 & 57.0 & 47.3 & \underline{88.3} & \underline{81.3} & 75.7 & \underline{0.3} \\
 & + Web & \underline{71.3} & \underline{63.0} & \underline{48.3} & 84.3 & 80.7 & \underline{76.0} & 1.0 \\
\hline
\multirow{2}{*}{\makecell{Gemini 3.5\\Flash}} & Guided RAG & \underline{73.7} & \underline{63.7} & \underline{50.7} & \underline{92.7} & 88.7 & 83.0 & \textbf{\underline{0.0}} \\
 & + Web & 71.0 & 61.7 & 49.7 & 92.3 & \underline{89.3} & \textbf{\underline{84.7}} & \textbf{\underline{0.0}} \\
\hline
\multirow{2}{*}{\makecell{GPT 5.4\\Nano}} & Guided RAG & 53.7 & 37.0 & 25.0 & 74.0 & 66.0 & 53.7 & \underline{8.7} \\
 & + Web & \underline{64.3} & \underline{51.0} & \underline{37.3} & \underline{75.0} & \underline{67.7} & \underline{61.0} & 10.7 \\
\hline
\multirow{2}{*}{\makecell{GPT\\5.5}} & Guided RAG & 73.0 & 63.3 & 50.3 & 92.3 & 88.3 & 82.7 & \textbf{\underline{0.0}} \\
 & + Web & \textbf{\underline{74.3}} & \textbf{\underline{65.7}} & \textbf{\underline{52.0}} & \textbf{\underline{93.3}} & \textbf{\underline{90.7}} & \underline{83.3} & \textbf{\underline{0.0}} \\
\hline
\multirow{2}{*}{\makecell{Mistral\\Small 4}} & Guided RAG & 63.3 & 50.0 & \underline{38.7} & 79.7 & 69.7 & 58.7 & \underline{9.0} \\
 & + Web & \underline{69.0} & \underline{55.0} & 38.0 & \underline{80.0} & \underline{75.0} & \underline{64.0} & 20.3 \\
\hline
\multirow{2}{*}{\makecell{Mistral\\Medium 3.5}} & Guided RAG & 64.7 & 53.7 & 44.0 & 81.7 & 75.7 & 70.0 & \underline{2.3} \\
 & + Web & \underline{71.0} & \underline{59.0} & \underline{46.0} & \underline{87.7} & \underline{82.0} & \underline{76.0} & 8.7 \\
\hline
\bottomrule
\end{tabular}}
\vspace{-3mm}
\end{table}

%% file: tables/signficance_test_notes_top5.tex

\begin{table}[htbp]
\centering
\caption{Effect of legal-note retrieval on 10-digit Accuracy@5 for Guided RAG on CROSS. \(\Delta\) denotes the difference between including and excluding legal notes (pp). Two-sided exact
McNemar tests with Holm correction across models.}
\label{tab:mcnemar_notes_cross_rulings_top5}
\resizebox{0.8\textwidth}{!}{%
\begin{tabular}{l|ccc|cc}
\toprule
Model & Notes excluded (\%) & Notes included (\%) & $\Delta$ (pp) & $p$ & $p_{\mathrm{Holm}}$ \\
\midrule
Claude 4.5 Haiku & 58.0 & 65.3 & +7.3 & 0.0115 & 0.0922 \\
\rowcolor{rowshade}Claude 4.6 Sonnet & 79.0 & 81.0 & +2.0 & 0.504 & 1.00 \\
Gemini 3.1 Flash Lite & 68.0 & 67.0 & -1.0 & 0.791 & 1.00 \\
\rowcolor{rowshade}Gemini 3.5 Flash & 89.3 & 89.7 & +0.3 & 1.00 & 1.00 \\
GPT 5.4 Nano & 42.0 & 41.3 & -0.7 & 0.910 & 1.00 \\
\rowcolor{rowshade}GPT 5.5 & 84.7 & 88.0 & +3.3 & 0.0525 & 0.367 \\
Mistral Small 4 & 48.3 & 49.0 & +0.7 & 0.915 & 1.00 \\
\rowcolor{rowshade}Mistral Medium 3.5 & 69.0 & 64.7 & -4.3 & 0.124 & 0.742 \\
\bottomrule
\end{tabular}}
\end{table}

%% file: tables/significance_test_notes_essential_top5.tex
\begin{table}[htbp]
\centering
\caption{Effect of legal-note retrieval on 10-digit Accuracy@5 for Guided RAG on the notes-essential CROSS subset. \(\Delta\) denotes the difference between including and excluding legal notes (pp). Two-sided exact McNemar tests with Holm correction across models.}
\label{tab:mcnemar_notes_cross_rulings_notes_essential_top5}
\resizebox{.8\textwidth}{!}{%
\begin{tabular}{l|ccc|cc}
\toprule
Model & Notes excluded (\%) & Notes included (\%) & $\Delta$ (pp) & $p$ & $p_{\mathrm{Holm}}$ \\
\midrule
Claude 4.5 Haiku & 46.8 & 59.5 & +12.7 & 0.00126 & 0.0101 \\
\rowcolor{rowshade}Claude 4.6 Sonnet & 72.8 & 77.5 & +4.6 & 0.256 & 1.00 \\
Gemini 3.1 Flash Lite & 56.1 & 57.8 & +1.7 & 0.743 & 1.00 \\
\rowcolor{rowshade}Gemini 3.5 Flash & 86.7 & 87.9 & +1.2 & 0.754 & 1.00 \\
GPT 5.4 Nano & 38.7 & 35.8 & -2.9 & 0.560 & 1.00 \\
\rowcolor{rowshade}GPT 5.5 & 79.8 & 84.4 & +4.6 & 0.0768 & 0.538 \\
Mistral Small 4 & 41.0 & 42.2 & +1.2 & 0.894 & 1.00 \\
\rowcolor{rowshade}Mistral Medium 3.5 & 59.0 & 58.4 & -0.6 & 1.00 & 1.00 \\
\bottomrule
\end{tabular}}
\end{table}

%% file: tables/per_dataset_results_table.tex
\begin{table}[htbp]
\centering
\caption{Classification performance, efficiency, and code validity across models and retrieval strategies on HSCodeComp (HTSUS). \underline{Underlined} values indicate the best result within each model; \textbf{bold} values indicate the best result across all models.}
\label{tab:results_hscodecomp}
\resizebox{\textwidth}{!}{%
\renewcommand{\arraystretch}{1.25}
\begin{tabular}{c|c|ccc|ccc|ccc|c}
\toprule
\multirow{2}{*}{\textbf{Model}} & \multirow{2}{*}{\textbf{Method}} & \multicolumn{3}{c|}{\textbf{Top-1 Accuracy (\%)}} & \multicolumn{3}{c|}{\textbf{Top-5 Accuracy (\%)}} & \multirow{2}{*}{\makecell{\textbf{Latency}\\\textbf{p50 (s)}}} & \multirow{2}{*}{\makecell{\textbf{Input Tok.}\\\textbf{/ query}}} & \multirow{2}{*}{\makecell{\textbf{Output Tok.}\\\textbf{/ query}}} & \multirow{2}{*}{\makecell{\textbf{Invalid Code}\\\textbf{Task Rate (\%)}}} \\
\cmidrule(lr){3-5}\cmidrule(lr){6-8}
 & & \textbf{4-digit} & \textbf{6-digit} & \textbf{10-digit} & \textbf{4-digit} & \textbf{6-digit} & \textbf{10-digit} & & & & \\
\midrule
\multirow{6}{*}{\makecell{Claude\\4.5\\Haiku}} & Parametric & 44.7 & 14.3 & 2.7 & 59.0 & 32.0 & 5.0 & 10.2 & 1,090 & 962 & 100.0 \\
 & Web & \underline{66.0} & 54.3 & 33.3 & 79.0 & 71.3 & 52.0 & 84.8 & 31,915 & 4,700 & 90.0 \\
 & Endline RAG & 62.0 & 48.7 & 36.3 & 73.7 & 66.0 & 55.7 & 22.7 & 33,840 & 1,900 & 19.0 \\
 & Heading RAG & 56.0 & 45.3 & 35.3 & 77.7 & 68.3 & 60.7 & 25.6 & 24,006 & 2,150 & 17.3 \\
 & Guided RAG & 63.0 & 49.3 & 39.0 & \underline{83.0} & \underline{78.3} & \underline{71.0} & 46.2 & 9,676 & 3,432 & 4.7 \\
 & Guided RAG + Web & \underline{66.0} & \underline{56.0} & \underline{46.0} & 80.7 & 76.0 & 70.7 & 63.3 & 16,419 & 5,636 & \underline{4.3} \\
\hline
\multirow{6}{*}{\makecell{Claude\\4.6\\Sonnet}} & Parametric & 59.3 & 38.7 & 16.7 & 69.7 & 55.7 & 31.0 & 20.1 & 1,194 & 1,043 & 98.7 \\
 & Web & 70.0 & \underline{62.0} & 42.0 & 86.0 & 83.0 & 70.0 & 128.0 & 39,301 & 3,767 & 88.7 \\
 & Endline RAG & 65.7 & 56.0 & 43.3 & 79.3 & 73.3 & 67.7 & 44.7 & 28,547 & 2,012 & 0.7 \\
 & Heading RAG & 68.7 & 57.7 & 45.3 & 86.7 & 83.0 & 77.0 & 48.6 & 22,560 & 2,195 & 2.3 \\
 & Guided RAG & 66.0 & 57.3 & 46.0 & \underline{89.7} & 86.3 & 78.0 & 102.3 & 13,767 & 5,159 & 0.7 \\
 & Guided RAG + Web & \underline{71.0} & \underline{62.0} & \underline{49.3} & 89.3 & \underline{86.7} & \underline{82.3} & 109.4 & 19,801 & 5,668 & \underline{\textbf{0.0}} \\
\hline
\multirow{6}{*}{\makecell{Gemini\\3.1\\Flash\\Lite}} & Parametric & 64.0 & 54.7 & 25.3 & 78.3 & 72.0 & 45.0 & 3.5 & 1,161 & 382 & 97.3 \\
 & Web & 69.0 & 60.0 & 43.3 & 83.3 & 78.3 & 67.7 & 96.2 & 55,700 & 944 & 82.7 \\
 & Endline RAG & 65.3 & 51.7 & 36.3 & 72.7 & 66.0 & 56.7 & 8.8 & 26,307 & 404 & 0.7 \\
 & Heading RAG & 64.0 & 53.3 & 41.0 & 81.7 & 78.7 & 71.3 & 10.6 & 23,284 & 472 & 2.0 \\
 & Guided RAG & 69.7 & 57.0 & 47.3 & \underline{88.3} & \underline{81.3} & 75.7 & 18.4 & 8,327 & 1,298 & \underline{0.3} \\
 & Guided RAG + Web & \underline{71.3} & \underline{63.0} & \underline{48.3} & 84.3 & 80.7 & \underline{76.0} & 21.0 & 12,691 & 1,460 & 1.0 \\
\hline
\multirow{6}{*}{\makecell{Gemini\\3.5\\Flash}} & Parametric & 72.0 & 63.7 & 28.7 & 89.3 & 86.3 & 58.7 & 23.3 & 1,190 & 4,861 & 92.3 \\
 & Web & 72.0 & 62.0 & 42.3 & 89.3 & 86.7 & 70.7 & 126.0 & 53,074 & 8,635 & 86.3 \\
 & Endline RAG & 67.3 & 58.0 & 44.7 & 81.7 & 78.7 & 73.0 & 25.8 & 26,300 & 3,687 & 1.3 \\
 & Heading RAG & 73.0 & \underline{64.3} & \underline{50.7} & 90.3 & 87.0 & 82.3 & 36.8 & 23,729 & 5,082 & \underline{\textbf{0.0}} \\
 & Guided RAG & \underline{73.7} & 63.7 & \underline{50.7} & \underline{92.7} & 88.7 & 83.0 & 59.4 & 8,799 & 8,300 & \underline{\textbf{0.0}} \\
 & Guided RAG + Web & 71.0 & 61.7 & 49.7 & 92.3 & \underline{89.3} & \underline{\textbf{84.7}} & 62.7 & 12,932 & 8,928 & \underline{\textbf{0.0}} \\
\hline
\multirow{6}{*}{\makecell{GPT\\5.4\\Nano}} & Parametric & 48.3 & 22.0 & 2.0 & 64.3 & 42.7 & 9.7 & 6.4 & 979 & 754 & 100.0 \\
 & Web & \underline{71.3} & \underline{56.3} & 35.3 & \underline{80.0} & \underline{68.0} & 44.7 & 62.1 & 22,416 & 1,541 & 79.7 \\
 & Endline RAG & 52.7 & 34.3 & 22.7 & 61.3 & 53.3 & 45.3 & 17.7 & 24,590 & 1,550 & 13.0 \\
 & Heading RAG & 44.3 & 28.3 & 18.0 & 62.7 & 52.3 & 42.0 & 16.2 & 18,100 & 1,570 & 28.7 \\
 & Guided RAG & 53.7 & 37.0 & 25.0 & 74.0 & 66.0 & 53.7 & 35.1 & 8,615 & 2,985 & \underline{8.7} \\
 & Guided RAG + Web & 64.3 & 51.0 & \underline{37.3} & 75.0 & 67.7 & \underline{61.0} & 37.8 & 14,128 & 2,711 & 10.7 \\
\hline
\multirow{6}{*}{\makecell{GPT\\5.5}} & Parametric & 71.0 & 61.3 & 34.0 & 90.3 & 89.0 & 60.7 & 67.1 & 983 & 5,065 & 90.7 \\
 & Web & 73.0 & 63.0 & 45.3 & 90.3 & 87.7 & 72.0 & 119.7 & 18,713 & 4,920 & 76.3 \\
 & Endline RAG & 69.3 & 59.0 & 45.3 & 79.3 & 75.0 & 70.3 & 62.8 & 24,443 & 3,364 & 0.3 \\
 & Heading RAG & 72.3 & 62.3 & 49.7 & 90.3 & 88.3 & 83.0 & 63.8 & 18,274 & 3,517 & \underline{\textbf{0.0}} \\
 & Guided RAG & 73.0 & 63.3 & 50.3 & 92.3 & 88.3 & 82.7 & 105.9 & 9,007 & 6,596 & \underline{\textbf{0.0}} \\
 & Guided RAG + Web & \underline{\textbf{74.3}} & \underline{\textbf{65.7}} & \underline{\textbf{52.0}} & \underline{\textbf{93.3}} & \underline{\textbf{90.7}} & \underline{83.3} & 98.9 & 13,973 & 6,654 & \underline{\textbf{0.0}} \\
\hline
\multirow{6}{*}{\makecell{Mistral\\Small\\4}} & Parametric & 43.3 & 20.0 & 1.0 & 61.7 & 39.7 & 3.7 & 10.5 & 1,116 & 1,294 & 100.0 \\
 & Web & 65.3 & 48.0 & 22.3 & 76.7 & 63.0 & 36.3 & 79.2 & 24,445 & 4,321 & 78.7 \\
 & Endline RAG & 60.7 & 41.7 & 25.3 & 70.7 & 62.7 & 48.3 & 35.3 & 28,735 & 2,370 & 11.7 \\
 & Heading RAG & 55.3 & 41.0 & 29.3 & 68.3 & 60.7 & 47.7 & 37.2 & 25,993 & 2,131 & 28.7 \\
 & Guided RAG & 63.3 & 50.0 & \underline{38.7} & 79.7 & 69.7 & 58.7 & 40.4 & 10,042 & 3,263 & \underline{9.0} \\
 & Guided RAG + Web & \underline{69.0} & \underline{55.0} & 38.0 & \underline{80.0} & \underline{75.0} & \underline{64.0} & 48.8 & 15,266 & 3,850 & 20.3 \\
\hline
\multirow{6}{*}{\makecell{Mistral\\Medium\\3.5}} & Parametric & 55.3 & 29.0 & 9.7 & 67.0 & 50.3 & 17.7 & 22.5 & 961 & 1,101 & 100.0 \\
 & Web & 65.0 & 48.3 & 28.0 & 79.7 & 67.7 & 41.0 & 198.1 & 39,328 & 6,342 & 89.3 \\
 & Endline RAG & 66.7 & 51.7 & 37.0 & 74.0 & 67.0 & 60.3 & 98.0 & 29,462 & 3,134 & 12.0 \\
 & Heading RAG & 59.3 & 50.3 & 38.3 & 79.7 & 74.0 & 65.0 & 97.0 & 25,616 & 3,097 & 16.7 \\
 & Guided RAG & 64.7 & 53.7 & 44.0 & 81.7 & 75.7 & 70.0 & 94.5 & 9,953 & 4,311 & \underline{2.3} \\
 & Guided RAG + Web & \underline{71.0} & \underline{59.0} & \underline{46.0} & \underline{87.7} & \underline{82.0} & \underline{76.0} & 117.3 & 15,726 & 4,914 & 8.7 \\
\hline
\bottomrule
\end{tabular}}
\end{table}

\begin{table}[htbp]
\centering
\caption{Classification performance, efficiency, and code validity across models and retrieval strategies on Cross-Rulings (HTSUS). \underline{Underlined} values indicate the best result within each model; \textbf{bold} values indicate the best result across all models. }
\label{tab:results_cross_rulings}
\resizebox{\textwidth}{!}{%
\renewcommand{\arraystretch}{1.25}
\begin{tabular}{c|c|ccc|ccc|ccc|c}
\toprule
\multirow{2}{*}{\textbf{Model}} & \multirow{2}{*}{\textbf{Method}} & \multicolumn{3}{c|}{\textbf{Top-1 Accuracy (\%)}} & \multicolumn{3}{c|}{\textbf{Top-5 Accuracy (\%)}} & \multirow{2}{*}{\makecell{\textbf{Latency}\\\textbf{p50 (s)}}} & \multirow{2}{*}{\makecell{\textbf{Input Tok.}\\\textbf{/ query}}} & \multirow{2}{*}{\makecell{\textbf{Output Tok.}\\\textbf{/ query}}} & \multirow{2}{*}{\makecell{\textbf{Invalid Code}\\\textbf{Task Rate (\%)}}} \\
\cmidrule(lr){3-5}\cmidrule(lr){6-8}
 & & \textbf{4-digit} & \textbf{6-digit} & \textbf{10-digit} & \textbf{4-digit} & \textbf{6-digit} & \textbf{10-digit} & & & & \\
\midrule
\multirow{6}{*}{\makecell{Claude\\4.5\\Haiku}} & Parametric & 44.7 & 18.7 & 0.7 & 61.7 & 31.3 & 1.3 & 10.8 & 1,190 & 1,056 & 100.0 \\
 & Web & 69.0 & 58.7 & 36.7 & \underline{85.3} & 77.0 & 49.7 & 98.3 & 34,956 & 5,299 & 95.3 \\
 & Endline RAG & 54.7 & 43.3 & 23.7 & 62.3 & 56.3 & 43.7 & 22.9 & 33,998 & 2,018 & 15.0 \\
 & Heading RAG & 53.3 & 43.7 & 29.7 & 72.0 & 62.3 & 48.3 & 31.0 & 28,979 & 2,273 & 22.0 \\
 & Guided RAG & 53.7 & 43.7 & 32.3 & 74.3 & 67.3 & 58.0 & 56.1 & 11,007 & 5,084 & 7.7 \\
 & Guided RAG + Web & \underline{71.7} & \underline{66.3} & \underline{50.0} & 82.3 & \underline{81.0} & \underline{75.0} & 68.9 & 17,050 & 6,585 & \underline{6.7} \\
\hline
\multirow{6}{*}{\makecell{Claude\\4.6\\Sonnet}} & Parametric & 61.3 & 53.0 & 14.3 & 85.7 & 77.7 & 26.7 & 27.3 & 1,202 & 1,559 & 99.7 \\
 & Web & 81.0 & 73.7 & 58.7 & 90.3 & 86.7 & 72.7 & 141.9 & 40,498 & 4,355 & 93.0 \\
 & Endline RAG & 60.0 & 51.0 & 37.3 & 73.0 & 68.3 & 59.0 & 51.5 & 28,612 & 2,412 & 1.7 \\
 & Heading RAG & 65.3 & 57.3 & 46.0 & 87.3 & 83.3 & 80.3 & 62.8 & 26,356 & 2,735 & 1.3 \\
 & Guided RAG & 65.7 & 57.3 & 46.7 & 89.0 & 85.0 & 79.0 & 114.8 & 14,737 & 6,023 & 0.7 \\
 & Guided RAG + Web & \underline{81.3} & \underline{76.0} & \underline{68.7} & \underline{94.0} & \underline{93.0} & \underline{91.0} & 123.5 & 20,783 & 6,561 & \underline{0.3} \\
\hline
\multirow{6}{*}{\makecell{Gemini\\3.1\\Flash\\Lite}} & Parametric & 63.0 & 50.0 & 16.0 & 74.3 & 67.0 & 33.0 & 3.4 & 1,088 & 397 & 98.3 \\
 & Web & \underline{84.0} & \underline{80.3} & 62.7 & \underline{90.3} & \underline{88.3} & 75.3 & 103.9 & 56,601 & 984 & 86.7 \\
 & Endline RAG & 54.7 & 45.3 & 25.0 & 62.7 & 58.0 & 45.3 & 8.9 & 26,444 & 426 & 1.7 \\
 & Heading RAG & 58.0 & 46.7 & 32.3 & 75.3 & 69.7 & 59.3 & 10.4 & 27,877 & 506 & 3.7 \\
 & Guided RAG & 62.3 & 52.3 & 37.3 & 83.7 & 76.3 & 68.0 & 17.1 & 8,641 & 1,334 & \underline{0.3} \\
 & Guided RAG + Web & 80.0 & 74.7 & \underline{64.3} & 89.7 & 87.7 & \underline{82.7} & 22.3 & 13,258 & 1,500 & 3.0 \\
\hline
\multirow{6}{*}{\makecell{Gemini\\3.5\\Flash}} & Parametric & 72.7 & 64.7 & 26.0 & 89.0 & 85.3 & 48.0 & 29.7 & 1,289 & 6,120 & 95.3 \\
 & Web & \underline{87.7} & \underline{\textbf{84.7}} & 62.7 & 94.3 & 93.3 & 79.3 & 137.0 & 51,918 & 10,129 & 91.7 \\
 & Endline RAG & 66.0 & 59.0 & 49.0 & 76.3 & 73.0 & 64.7 & 32.2 & 28,186 & 5,318 & 1.3 \\
 & Heading RAG & 72.3 & 66.0 & 57.7 & 93.0 & 89.0 & 87.7 & 43.5 & 30,554 & 7,046 & 0.3 \\
 & Guided RAG & 72.0 & 66.0 & 59.3 & 94.0 & 91.0 & 89.3 & 69.8 & 9,419 & 10,432 & \underline{\textbf{0.0}} \\
 & Guided RAG + Web & 87.3 & 83.0 & \underline{79.7} & \underline{96.0} & \underline{94.7} & \underline{93.7} & 74.6 & 13,321 & 10,332 & \underline{\textbf{0.0}} \\
\hline
\multirow{6}{*}{\makecell{GPT\\5.4\\Nano}} & Parametric & 48.0 & 22.3 & 1.7 & 57.0 & 41.7 & 3.0 & 4.9 & 965 & 600 & 100.0 \\
 & Web & \underline{70.0} & \underline{61.0} & \underline{37.7} & \underline{79.0} & \underline{72.0} & 46.3 & 67.3 & 23,314 & 1,714 & 80.3 \\
 & Endline RAG & 48.0 & 34.3 & 13.3 & 57.0 & 48.3 & 32.3 & 17.9 & 24,523 & 1,662 & 16.7 \\
 & Heading RAG & 37.0 & 23.0 & 9.7 & 53.7 & 42.3 & 24.3 & 20.1 & 21,510 & 1,679 & 31.3 \\
 & Guided RAG & 49.0 & 34.7 & 17.0 & 69.7 & 61.3 & 42.0 & 33.9 & 9,205 & 3,137 & \underline{11.3} \\
 & Guided RAG + Web & 64.0 & 54.7 & 37.0 & 71.3 & 65.7 & \underline{52.0} & 43.7 & 15,030 & 3,050 & 13.7 \\
\hline
\multirow{6}{*}{\makecell{GPT\\5.5}} & Parametric & 73.3 & 66.3 & 31.0 & 91.7 & 88.0 & 51.7 & 77.1 & 995 & 5,441 & 88.0 \\
 & Web & 82.0 & 78.0 & 62.7 & 94.3 & 93.3 & 80.7 & 129.3 & 19,158 & 5,197 & 74.3 \\
 & Endline RAG & 63.7 & 57.0 & 46.0 & 74.7 & 71.0 & 65.3 & 73.3 & 24,622 & 4,005 & \underline{\textbf{0.0}} \\
 & Heading RAG & 70.7 & 64.7 & 57.3 & 91.0 & 90.3 & 88.3 & 74.9 & 21,550 & 4,276 & \underline{\textbf{0.0}} \\
 & Guided RAG & 69.3 & 64.0 & 57.3 & 92.0 & 89.3 & 84.7 & 122.1 & 9,402 & 7,594 & \underline{\textbf{0.0}} \\
 & Guided RAG + Web & \underline{\textbf{88.7}} & \underline{\textbf{84.7}} & \underline{\textbf{81.7}} & \underline{\textbf{97.7}} & \underline{\textbf{96.7}} & \underline{\textbf{95.7}} & 115.0 & 14,394 & 7,371 & \underline{\textbf{0.0}} \\
\hline
\multirow{6}{*}{\makecell{Mistral\\Small\\4}} & Parametric & 45.0 & 19.7 & 0.7 & 63.0 & 36.3 & 1.3 & 9.0 & 994 & 923 & 100.0 \\
 & Web & 68.3 & 56.0 & 27.0 & 79.3 & 68.3 & 38.0 & 88.4 & 24,830 & 4,520 & 83.7 \\
 & Endline RAG & 51.7 & 38.7 & 18.7 & 61.7 & 55.7 & 38.0 & 36.5 & 28,736 & 2,467 & 14.0 \\
 & Heading RAG & 43.3 & 31.0 & 19.0 & 59.0 & 50.7 & 36.3 & 46.4 & 30,389 & 2,314 & 31.7 \\
 & Guided RAG & 50.7 & 38.7 & 24.0 & 65.7 & 59.7 & 48.3 & 46.8 & 10,537 & 3,485 & \underline{6.7} \\
 & Guided RAG + Web & \underline{78.3} & \underline{73.0} & \underline{62.3} & \underline{89.3} & \underline{85.0} & \underline{79.3} & 50.0 & 15,940 & 4,186 & 20.3 \\
\hline
\multirow{6}{*}{\makecell{Mistral\\Medium\\3.5}} & Parametric & 48.3 & 23.3 & 3.0 & 72.7 & 44.3 & 7.0 & 20.5 & 915 & 1,047 & 100.0 \\
 & Web & 65.0 & 51.0 & 27.3 & 80.3 & 69.7 & 38.0 & 206.2 & 39,952 & 6,485 & 94.7 \\
 & Endline RAG & 56.7 & 45.0 & 28.0 & 65.7 & 60.7 & 48.3 & 110.3 & 30,684 & 3,562 & 10.0 \\
 & Heading RAG & 55.7 & 46.0 & 32.3 & 76.7 & 68.7 & 57.0 & 111.7 & 31,715 & 3,530 & 23.0 \\
 & Guided RAG & 56.7 & 48.0 & 37.7 & 82.0 & 76.7 & 69.0 & 101.6 & 10,788 & 4,772 & \underline{3.7} \\
 & Guided RAG + Web & \underline{82.0} & \underline{78.0} & \underline{72.0} & \underline{92.3} & \underline{91.7} & \underline{86.7} & 137.8 & 16,357 & 5,107 & 10.7 \\
\hline
\bottomrule
\end{tabular}}
\end{table}

\begin{table}[htbp]
\centering
\caption{Classification performance, efficiency, and code validity across models and retrieval strategies on EBTI (TARIC). \underline{Underlined} values indicate the best result within each model; \textbf{bold} values indicate the best result across all models.}
\label{tab:results_ebti}
\resizebox{\textwidth}{!}{%
\renewcommand{\arraystretch}{1.25}
\begin{tabular}{c|c|ccc|ccc|ccc|c}
\toprule
\multirow{2}{*}{\textbf{Model}} & \multirow{2}{*}{\textbf{Method}} & \multicolumn{3}{c|}{\textbf{Top-1 Accuracy (\%)}} & \multicolumn{3}{c|}{\textbf{Top-5 Accuracy (\%)}} & \multirow{2}{*}{\makecell{\textbf{Latency}\\\textbf{p50 (s)}}} & \multirow{2}{*}{\makecell{\textbf{Input Tok.}\\\textbf{/ query}}} & \multirow{2}{*}{\makecell{\textbf{Output Tok.}\\\textbf{/ query}}} & \multirow{2}{*}{\makecell{\textbf{Invalid Code}\\\textbf{Task Rate (\%)}}} \\
\cmidrule(lr){3-5}\cmidrule(lr){6-8}
 & & \textbf{4-digit} & \textbf{6-digit} & \textbf{10-digit} & \textbf{4-digit} & \textbf{6-digit} & \textbf{10-digit} & & & & \\
\midrule
\multirow{6}{*}{\makecell{Claude\\4.5\\Haiku}} & Parametric & 56.3 & 15.7 & 1.3 & 67.0 & 26.3 & 5.0 & 11.9 & 1,435 & 1,154 & 100.0 \\
 & Web & 79.3 & 68.3 & 35.7 & 86.0 & 76.3 & 47.3 & 80.9 & 33,376 & 4,852 & 94.3 \\
 & Endline RAG & 67.3 & 55.3 & 46.3 & 79.0 & 70.7 & 64.7 & 28.5 & 53,741 & 2,150 & 28.0 \\
 & Heading RAG & 69.3 & 61.0 & 52.7 & 86.3 & 77.7 & 72.7 & 30.5 & 41,287 & 2,181 & 34.7 \\
 & Guided RAG & 74.3 & 64.0 & 58.3 & 89.0 & 85.3 & \underline{83.7} & 61.2 & 14,185 & 5,045 & \underline{8.0} \\
 & Guided RAG + Web & \underline{82.3} & \underline{73.3} & \underline{67.3} & \underline{90.3} & \underline{86.0} & 83.0 & 68.2 & 20,977 & 6,493 & 13.7 \\
\hline
\multirow{6}{*}{\makecell{Claude\\4.6\\Sonnet}} & Parametric & 79.3 & 62.0 & 13.7 & 90.0 & 74.7 & 23.0 & 27.8 & 1,589 & 1,563 & 100.0 \\
 & Web & \underline{87.7} & \underline{81.7} & 50.7 & 92.3 & 89.0 & 56.0 & 129.5 & 43,460 & 4,131 & 96.0 \\
 & Endline RAG & 74.3 & 66.3 & 60.3 & 82.7 & 80.3 & 76.3 & 49.6 & 39,822 & 2,464 & 2.7 \\
 & Heading RAG & 80.7 & 75.0 & 70.3 & 93.0 & 91.0 & 90.3 & 57.7 & 38,394 & 2,468 & 1.0 \\
 & Guided RAG & 82.3 & 75.7 & 70.3 & \underline{94.7} & 92.3 & 91.7 & 109.2 & 19,161 & 5,942 & 0.7 \\
 & Guided RAG + Web & \underline{87.7} & 81.0 & \underline{75.7} & \underline{94.7} & \underline{94.3} & \underline{93.7} & 118.2 & 26,206 & 6,850 & \underline{0.3} \\
\hline
\multirow{6}{*}{\makecell{Gemini\\3.1\\Flash\\Lite}} & Parametric & 75.3 & 57.3 & 23.0 & 83.0 & 72.7 & 41.3 & 4.1 & 1,198 & 374 & 97.3 \\
 & Web & 80.7 & 73.7 & 44.3 & 87.7 & 82.7 & 61.3 & 88.9 & 54,285 & 901 & 89.7 \\
 & Endline RAG & 69.7 & 59.7 & 51.0 & 77.7 & 72.0 & 68.0 & 7.4 & 33,043 & 424 & 3.0 \\
 & Heading RAG & 74.3 & 66.0 & 59.7 & 86.3 & 83.3 & 81.3 & 9.4 & 33,939 & 491 & 2.3 \\
 & Guided RAG & 78.3 & 68.0 & 58.3 & 90.7 & 85.0 & 84.0 & 15.1 & 11,223 & 1,414 & \underline{1.7} \\
 & Guided RAG + Web & \underline{83.7} & \underline{76.3} & \underline{70.0} & \underline{91.7} & \underline{87.7} & \underline{85.7} & 20.1 & 15,339 & 1,572 & 2.0 \\
\hline
\multirow{6}{*}{\makecell{Gemini\\3.5\\Flash}} & Parametric & 83.0 & 76.3 & 39.7 & 93.3 & 89.7 & 59.7 & 31.1 & 1,330 & 5,306 & 96.3 \\
 & Web & 86.0 & 81.0 & 56.3 & 94.7 & 93.7 & 74.3 & 134.9 & 56,774 & 9,863 & 92.0 \\
 & Endline RAG & 78.0 & 71.7 & 65.7 & 83.3 & 81.3 & 77.3 & 24.8 & 33,918 & 4,171 & 1.3 \\
 & Heading RAG & 84.3 & 78.0 & 73.3 & 94.7 & 94.0 & 93.7 & 43.5 & 34,558 & 4,879 & 0.7 \\
 & Guided RAG & 84.3 & 78.3 & 74.3 & 96.3 & 93.7 & 92.7 & 78.4 & 11,578 & 9,255 & \underline{\textbf{0.0}} \\
 & Guided RAG + Web & \underline{86.3} & \underline{82.3} & \underline{78.7} & \underline{97.0} & \underline{96.3} & \underline{96.0} & 67.5 & 15,806 & 10,485 & \underline{\textbf{0.0}} \\
\hline
\multirow{6}{*}{\makecell{GPT\\5.4\\Nano}} & Parametric & 61.7 & 32.3 & 7.7 & 71.3 & 49.0 & 13.0 & 9.3 & 1,068 & 700 & 100.0 \\
 & Web & \underline{75.7} & 62.3 & 30.3 & 82.7 & 71.0 & 39.7 & 60.5 & 21,793 & 1,848 & 87.7 \\
 & Endline RAG & 63.7 & 46.7 & 31.3 & 70.7 & 60.7 & 51.7 & 16.9 & 30,595 & 1,667 & 15.3 \\
 & Heading RAG & 61.7 & 45.7 & 32.7 & 76.0 & 66.3 & 54.3 & 18.1 & 28,947 & 1,693 & 26.0 \\
 & Guided RAG & 70.3 & 53.3 & 40.7 & \underline{85.3} & 74.3 & 67.0 & 37.4 & 13,749 & 3,558 & \underline{6.3} \\
 & Guided RAG + Web & \underline{75.7} & \underline{63.0} & \underline{49.0} & 83.0 & \underline{76.7} & \underline{69.0} & 48.4 & 17,510 & 3,417 & 7.0 \\
\hline
\multirow{6}{*}{\makecell{GPT\\5.5}} & Parametric & \underline{\textbf{90.0}} & \underline{\textbf{84.0}} & 45.7 & 96.7 & 95.3 & 58.0 & 80.9 & 1,079 & 4,606 & 91.0 \\
 & Web & \underline{\textbf{90.0}} & \underline{\textbf{84.0}} & 63.3 & 96.3 & 95.0 & 72.0 & 123.2 & 19,972 & 5,096 & 75.3 \\
 & Endline RAG & 80.0 & 73.3 & 67.7 & 84.0 & 81.3 & 78.7 & 56.8 & 30,604 & 3,290 & \underline{\textbf{0.0}} \\
 & Heading RAG & 88.3 & 82.0 & 78.0 & 95.7 & 94.7 & 94.7 & 76.2 & 29,428 & 3,866 & \underline{\textbf{0.0}} \\
 & Guided RAG & 87.0 & 81.3 & 78.0 & 96.7 & 95.7 & 95.3 & 120.8 & 13,122 & 7,077 & \underline{\textbf{0.0}} \\
 & Guided RAG + Web & 89.0 & \underline{\textbf{84.0}} & \underline{\textbf{80.3}} & \underline{\textbf{97.7}} & \underline{\textbf{97.0}} & \underline{\textbf{96.7}} & 114.9 & 17,392 & 7,451 & \underline{\textbf{0.0}} \\
\hline
\multirow{6}{*}{\makecell{Mistral\\Small\\4}} & Parametric & 52.0 & 22.3 & 2.3 & 68.0 & 39.0 & 6.3 & 11.5 & 1,056 & 1,031 & 100.0 \\
 & Web & 70.7 & 56.7 & 18.3 & 78.3 & 66.0 & 23.7 & 67.7 & 23,912 & 4,312 & 93.0 \\
 & Endline RAG & 65.3 & 47.0 & 35.0 & 75.7 & 67.7 & 57.7 & 40.4 & 35,918 & 2,547 & 14.3 \\
 & Heading RAG & 62.0 & 51.7 & 39.3 & 76.0 & 70.7 & 62.0 & 51.2 & 38,379 & 2,646 & 32.0 \\
 & Guided RAG & 64.3 & 55.0 & 47.7 & 78.3 & 71.7 & 68.7 & 44.7 & 12,239 & 3,881 & \underline{8.0} \\
 & Guided RAG + Web & \underline{78.0} & \underline{69.3} & \underline{58.7} & \underline{89.3} & \underline{84.3} & \underline{79.7} & 57.2 & 17,270 & 5,058 & 26.7 \\
\hline
\multirow{6}{*}{\makecell{Mistral\\Medium\\3.5}} & Parametric & 66.0 & 29.7 & 3.3 & 83.7 & 50.0 & 7.3 & 30.7 & 1,026 & 1,430 & 100.0 \\
 & Web & 71.7 & 58.3 & 17.0 & 81.7 & 70.0 & 28.0 & 205.3 & 41,529 & 6,082 & 87.7 \\
 & Endline RAG & 72.7 & 59.7 & 50.0 & 81.3 & 76.3 & 70.0 & 96.3 & 37,868 & 3,539 & 13.0 \\
 & Heading RAG & 67.0 & 60.0 & 53.0 & 83.7 & 79.0 & 76.3 & 116.2 & 37,481 & 3,280 & 17.7 \\
 & Guided RAG & 78.7 & 71.0 & 64.0 & 91.0 & 87.3 & 85.0 & 117.5 & 12,439 & 5,227 & \underline{5.0} \\
 & Guided RAG + Web & \underline{80.0} & \underline{73.0} & \underline{67.0} & \underline{93.3} & \underline{90.3} & \underline{88.0} & 146.8 & 19,517 & 5,638 & 6.7 \\
\hline
\bottomrule
\end{tabular}}
\end{table}

%% file: tables/significance_test_top1.tex
\begin{table}[htbp]
\centering
\caption{Statistical comparison of Heading RAG and Guided RAG for 10-digit Accuracy@1, pooled across all three datasets. \(\Delta\) denotes Guided RAG minus Heading RAG. Two-sided exact McNemar tests with Holm correction across models. \textbf{Bold} indicates statistical significance after Holm correction.}
\label{tab:mcnemar_top1}
\resizebox{.8\textwidth}{!}{%
\begin{tabular}{l|ccc|cc}
\toprule
Model & Heading RAG (\%) & Guided RAG (\%) & $\Delta$ (pp) & $p$ & $p_{\mathrm{Holm}}$ \\
\midrule
Claude 4.5 Haiku & 39.2 & 43.2 & +4.0 & 0.0181 & 0.0904 \\
\rowcolor{rowshade}Claude 4.6 Sonnet & 53.9 & 54.3 & +0.4 & 0.796 & 1.00 \\
Gemini 3.1 Flash Lite & 44.3 & 47.7 & +3.3 & 0.0294 & 0.118 \\
\rowcolor{rowshade}Gemini 3.5 Flash & 60.6 & 61.4 & +0.9 & 0.497 & 1.00 \\
GPT 5.4 Nano & 20.1 & 27.6 & +7.4 & 1.61e-06 & \textbf{1.29e-05} \\
\rowcolor{rowshade}GPT 5.5 & 61.7 & 61.9 & +0.2 & 0.911 & 1.00 \\
Mistral Small 4 & 29.2 & 36.8 & +7.6 & 4.81e-06 & \textbf{2.88e-05} \\
\rowcolor{rowshade}Mistral Medium 3.5 & 41.2 & 48.6 & +7.3 & 3.15e-06 & \textbf{2.21e-05} \\
\bottomrule
\end{tabular}}
\end{table}

%% file: tables/significance_test_top5.tex
\begin{table}[htbp]
\centering
\caption{Statistical comparison of Heading RAG and Guided RAG for 10-digit Accuracy@5, pooled across all three datasets. \(\Delta\) denotes Guided RAG minus Heading RAG. Two-sided exact McNemar tests with Holm correction across models. \textbf{Bold} indicates statistical significance after Holm correction.}
\label{tab:mcnemar_top5}
\resizebox{.8\textwidth}{!}{%
\begin{tabular}{l|ccc|cc}
\toprule
Model & Heading RAG (\%) & Guided RAG (\%) & $\Delta$ (pp) & $p$ & $p_{\mathrm{Holm}}$ \\
\midrule
Claude 4.5 Haiku & 60.6 & 70.9 & +10.3 & 3.68e-09 & \textbf{2.57e-08} \\
\rowcolor{rowshade}Claude 4.6 Sonnet & 82.6 & 82.9 & +0.3 & 0.848 & 1.00 \\
Gemini 3.1 Flash Lite & 70.7 & 75.9 & +5.2 & 0.000404 & \textbf{0.00161} \\
\rowcolor{rowshade}Gemini 3.5 Flash & 87.9 & 88.3 & +0.4 & 0.665 & 1.00 \\
GPT 5.4 Nano & 40.2 & 54.2 & +14.0 & 1.60e-13 & \textbf{1.28e-12} \\
\rowcolor{rowshade}GPT 5.5 & 88.7 & 87.6 & -1.1 & 0.220 & 0.661 \\
Mistral Small 4 & 48.7 & 58.6 & +9.9 & 3.25e-07 & \textbf{1.63e-06} \\
\rowcolor{rowshade}Mistral Medium 3.5 & 66.1 & 74.7 & +8.6 & 1.19e-08 & \textbf{7.12e-08} \\
\bottomrule
\end{tabular}}
\end{table}